\RequirePackage{ifpdf}
\documentclass[11pt,letterpaper]{article}
\pdfoutput=1
\usepackage{jheppub}
\usepackage{epsfig}
\usepackage{enumitem}
\usepackage{bbm,amsfonts}
\usepackage{rotating,graphicx}
\usepackage{amssymb,amsmath,amsfonts,mathtools}
\usepackage{fancybox,diagbox}
\usepackage{enumerate}
\usepackage{dsfont}
\usepackage{verbatim}
\usepackage{wrapfig}
\usepackage{slashed}
\usepackage{braket}
\usepackage{pdflscape}
\usepackage{accents}
\usepackage{afterpage}
\usepackage{mathrsfs}

\author[a]{Marco S. Bianchi,}
 
\affiliation[a]{Facultad de Ingeniería, Universidad San Sebastián, Santiago, Chile}

\emailAdd{marco.bianchi@uss.cl}  

\author[b,c]{Daniele Bielli,}

\affiliation[b]{Department of Mathematical Sciences, Durham University, 
Durham DH1 3LE, UK}
\affiliation[c]{Asia Pacific Center for Theoretical Physics, Pohang 37673, Korea}

\emailAdd{d.bielli4@gmail.com}  

\author[d]{Francisco Correa,}

\affiliation[d]{Departamento de F\'isica, Universidad de Santiago de Chile,
Av. V\'ictor Jara 3493, Estaci\'on Central, Santiago 9170124, Chile}

\emailAdd{francisco.correa.s@usach.cl}  

\author[e]{Luís Inzunza}

\affiliation[e]{Nuclear Physics Institute of the Czech Academy of Sciences,
\v{R}e\v{z}, Czech Republic}

\emailAdd{luis.inzunza.melo@gmail.cl}  

\abstract{Grinevich’s two-dimensional potentials are invisible at a prescribed positive energy, where the scattering amplitude vanishes for every incident and outgoing direction. We identify a subfamily of such potentials whose Schrödinger Hamiltonians are integrable at all energies, showing that tuning the spectral data to a common focal length is necessary and sufficient for quadratic integrability. With this tuning, the Schrödinger equation separates in confocal elliptic coordinates at every energy. For any given focal length and number of spectral pairs, the unique equilibrium of a folded hyperbolic Calogero model yields an integrable configuration, which is reminiscent of the connection between one-dimensional reflectionless potentials and Calogero–Moser dynamics.
}

\title{Integrable Quantum Invisibility in Two Dimensions}

\keywords{Integrable Hierarchies, Solitons Monopoles and Instantons, Integrable Field Theories}

\newcommand{\ii}{\mathrm{i}}

\DeclareMathOperator{\sech}{sech}
\DeclareMathOperator{\csch}{csch}

\begin{document}

\maketitle
\allowdisplaybreaks

\section{Introduction}

In one spatial dimension, the multi-soliton solutions of the Korteweg--de Vries (KdV) equation link integrability to reflectionless scattering \cite{KayMoses1956,matveev}: when interpreted as potentials in a Schr\"odinger equation, they transmit waves with unit probability at every continuum energy, up to an energy-dependent phase \cite{Bargmann1949,KayMoses1956}. The Dirac counterpart is provided by the Ablowitz--Kaup--Newell--Segur (AKNS) hierarchy: solitons of its nonlinear Schr\"odinger and modified KdV reductions yield reflectionless Dirac potentials \cite{CorreaDunnePlyushchay2009,CorreaJakubsky2014}. In the large-$N$ Gross--Neveu \cite{GrossNeveu1974} and chiral Nambu-Jona-Lasinio (NJL$_2$) \cite{NambuJonaLasinio1961} models, continuum fermions traverse kink condensates without reflection \cite{DHN1975fermion,Shei1976,TakahashiNitta2013}. Dunne and Thies identified the twisted kinks of NJL$_2$ as constituents of Gross--Neveu baryons and breathers in their time-dependent Hartree--Fock solutions \cite{DunneThiesPRL2013,DunneThies2014}. The connection between reflectionless scattering and soliton solutions has also been developed for lattice versions of these fermionic field theories \cite{BalasubramanianPatoaryGalitski2021}. For the static one-dimensional Schr\"odinger and Dirac soliton potentials, the corresponding stationary hierarchy yields a Lax--Novikov operator that commutes with the Hamiltonian and distinguishes right- and left-moving states at the same continuum energy \cite{matveev,CorreaDunnePlyushchay2009}.

In one spatial dimension, a particle at a given positive energy can propagate in only two directions, to the left or to the right. In two dimensions, by contrast, the propagation direction can take any angle in the plane. The scattering amplitude therefore depends on two continuous angular variables, specifying the incident and outgoing directions.
The connection between scattering and solitons also extends to integrable wave equations in $2+1$ dimensions.
For the Kadomtsev--Petviashvili I equation, the inverse-scattering construction uses a non-stationary Schr\"odinger operator \cite{FokasAblowitz1983}.
For the Davey--Stewartson II equation, localized solitons, or lumps, arise from discrete scattering data of a first-order system in the plane \cite{FokasAblowitz1984}.

Among these integrable systems, the Novikov--Veselov (NV) hierarchy is particularly relevant to quantum scattering, as its auxiliary linear problem is the stationary Schr\"odinger equation in the plane at a fixed energy $E_\ast$ \cite{Manakov1976,VeselovNovikov1984,NovikovVeselov1986},
\begin{equation}
H\psi=E_\ast\psi,\qquad H=-\Delta+V(x,y).
\end{equation}
In this setting, Grinevich and Novikov constructed two-dimensional analogues of the reflectionless multi-soliton potentials of the KdV hierarchy \cite{GrinevichNovikov1985,Grinevich1986,GrinevichNovikov1995}.
In the fixed-energy inverse-scattering problem, generalized eigenfunctions are parametrized by a complex spectral parameter $\lambda$.
After factoring out the incident plane wave, their dependence on $\lambda$ can be chosen to be rational, with finitely many simple poles subject to appropriate reality conditions. The resulting potentials are real, rational functions of the spatial coordinates that decay at infinity \cite{Grinevich1986,Grinevich2000}. Remarkably, these potentials are invisible at a prescribed positive energy $E_\ast=k^2$: the scattering amplitude vanishes for every pair of incident and outgoing directions, even though the wave is distorted in the vicinity of the potential. Rational potentials in the plane can also be constructed through the Moutard transformation, a two-dimensional generalization of the Darboux transformation \cite{TaimanovTsarev2008}. In one dimension, Darboux transformations have been used to construct invisible defects in complex crystals and $\mathcal{PT}$-symmetric systems \cite{LonghiDellaValle2013,CorreaJakubskyPlyushchay2015}, exploiting the analogy between paraxial light propagation and the Schr\"odinger equation. In certain one-dimensional $\mathcal{PT}$-symmetric perfectly invisible systems, the Lax--Novikov integral also generates nonlinear extensions of conformal and superconformal symmetries \cite{GuilartePlyushchay2017,GuilartePlyushchay2019}. More broadly, invisibility and cloaking have been extensively studied within the framework of transformation optics \cite{Leonhardt2006,PendrySchurigSmith2006}.

The Grinevich potentials bring these questions into the setting of two-dimensional integrable hierarchies.
Indeed, Grinevich showed that rational soliton solutions of the NV equation generate invisible potentials at the prescribed energy $E_\ast$ \cite{Grinevich1986}.
As in the KdV hierarchy, the nonlinear evolution of the potential admits a Lax representation, with the important distinction that the NV hierarchy evolves the scattering data at a fixed Schr\"odinger energy \cite{Manakov1976,VeselovNovikov1984,NovikovVeselov1986}.
The integrability of this evolution raises a further question about the stationary quantum problem itself.
Under what conditions does the two-dimensional Hamiltonian, describing an invisible scatterer, admit an additional integral of motion valid at all energies?

Since invisibility occurs at a prescribed energy $E_\ast$, it is natural to ask whether the corresponding scattering states possess additional symmetries. An operator $Q_{\mathrm{on-shell}}$ preserves the space of solutions of the stationary Schr\"odinger equation at this energy whenever \cite{Onda2010}
\begin{equation}
[H,Q_{\mathrm{on-shell}}]=\mathcal R(H-E_\ast),
\end{equation}
where $\mathcal R$ is a differential operator. This relation means that the commutator then vanishes on the solution space at $E_\ast$, without necessarily vanishing elsewhere in the spectrum.
Such a restriction of a symmetry to a particular subspace is closely related to the notion of particular integrability \cite{Turbiner2013} and to the broader concept of quasi-symmetry. In planar Dirac scattering, dressed symmetries act on the states at the energy of super-Klein tunneling \cite{CorreaInzunzaLechtenfeld2026}. Related notions of quasi-symmetry account for many-body scar dynamics \cite{RenLiangFang2021} and the suppression of band splittings under symmetry lowering \cite{LiZhangLiuLiu2024}. Here we ask whether the spectral data responsible for invisibility at a single energy can be tuned to produce an additional symmetry of the Hamiltonian at all energies.

In two spatial dimensions, quantum integrability requires the existence of an operator $Q$, independent of $H$, satisfying
\begin{equation}
[H,Q]=0.
\end{equation}
The simplest nontrivial possibility is a second-order integral \cite{MillerPostWinternitz2013}, whose existence, under standard nondegeneracy assumptions, is equivalent to orthogonal St\"ackel separation of the stationary Schr\"odinger equation \cite{Eisenhart1934,KalninsMiller1980}.
The corresponding compatibility condition on the potential is the classical Bertrand--Darboux equation \cite{Bertrand1857,Darboux1901,Whittaker1937}.

We show that a suitable tuning of the spectral poles characterising Grinevich's construction selects a subfamily of potentials that is integrable at all energies.
In particular, we consider real, centered potentials, whose spectral poles occur in quartets related by sign reversal and inversion. Each quartet corresponds to a localized structure, or lump, in the multi-soliton picture.

The simplest case of a single lump already admits a quadratic integral of motion, and the Schr\"odinger equation separates in elliptic coordinates.
The two-lump case illustrates why the relative positions of the spectral poles matter.
Consider two configurations, both invisible at the same energy $E_\ast$.
One possesses the full symmetry of a square $D_4$, yet admits no independent quadratic integral.
In the other, tuning the spectral poles produces a quadratic integral and allows the Schr\"odinger equation to separate in elliptic coordinates at every energy.

What tuning of the spectral data produces this additional conservation law for $N$ lumps?
To each spectral quartet we associate a focal parameter ${\cal F}_a$, finding that when these parameters coincide,
\begin{equation}
{\cal F}_1={\cal F}_2=\cdots={\cal F}_N,
\end{equation}
the polynomial $\tau$-function defining the potential factorizes into $N$ quadratic factors characterized by a common focal parameter.
The Schr\"odinger equation then separates at arbitrary energy in a single elliptic coordinate system with focal parameter $\ell$, and we explicitly construct the corresponding quadratic integral of motion.
Conversely, the Bertrand--Darboux equation implies that any independent quadratic integral requires the same common-focal condition.
This condition is therefore both necessary and sufficient for quadratic integrability within the generic regular centered family considered here.

The common-focal condition further admits a remarkable many-body interpretation.
The connection between soliton theory and Calogero--Moser systems goes back to the observation that the poles of rational KdV solutions satisfy the equilibrium equations of an interacting particle system \cite{AiraultMcKeanMoser1977}.
Equilibrium configurations of Calogero systems in external fields also have a well-known connection with the zeros of classical orthogonal polynomials \cite{CalogeroEquilibrium1977,OdakeSasaki2002}.
In two dimensions, Novikov related the construction of transparent potentials at fixed energy to trajectories of a Calogero--Moser flow \cite{Novikov1992}.
Beyond soliton dynamics, Calogero--Sutherland systems also provide an integrable description of conformal blocks \cite{IsachenkovSchomerus2018}.

Starting from the fixed-energy invisible Grinevich potentials, we find that a Calogero equilibrium in spectral space selects the configurations that are quantum integrable at all energies.
In logarithmic spectral coordinates, the common-focal equations become the force-balance equations of a folded hyperbolic Calogero system in an external field. The repulsive interactions between spectral particles compete with the external confinement, giving rise to a unique minimum of the auxiliary potential energy for any number of lumps and any prescribed positive focal length at fixed $E_\ast$.
The equilibrium positions thus provide a constructive way to determine the spectral data of an integrable invisible potential. In the strong-confinement limit, the squared rescaled equilibrium positions approach the zeros of a generalized Laguerre polynomial, while in the weak-confinement limit the logarithmic spectral coordinates become approximately equidistant.

The constructive aspect of our results can be summarized as follows:
\begin{equation}\label{eq:intro-relations}
\underbrace{\text{Fixed-energy invisibility}}_{\text{Grinevich potentials}}
\quad+\quad
\underbrace{\text{Spectral equilibrium}}_{\text{Hyperbolic Calogero}}
\quad\Longrightarrow\quad
\underbrace{\text{Quantum integrability}}_{\text{Elliptic separation}}.
\end{equation}

The paper is organized as follows. Section~\ref{sec:grinevich} introduces the fixed-energy scattering representation and centered real family, and presents one- and two-lump examples with physical checks. Section~\ref{sec:integrable-examples} works out elliptic separation and the quadratic symmetry for the one- and two-lump cases. Section~\ref{sec:allN-integrability} establishes the common-focal factorization and constructs the quadratic integral for arbitrary $N$. Section~\ref{sec:mechanism} uses the Bertrand--Darboux criterion to show why common focality is generically necessary and to clarify its relation to fixed-energy invisibility. Section~\ref{sec:calogero} interprets the same condition as a folded hyperbolic Calogero equilibrium. The Discussion summarizes the results and outlines further directions. The Appendices collect the details of the Pfaffian factorization proof and Bertrand--Darboux analysis.

\section{Grinevich invisible potentials}
\label{sec:grinevich}

Grinevich potentials are nonzero, real, rational, spatially decaying potentials constructed by inverse scattering at a prescribed energy. Here, invisibility means that the scattering amplitude vanishes for every pair of incident and outgoing directions at that energy, even though the wave function can be distorted in the vicinity of the potential. We first introduce the fixed-energy scattering variables and finite-pole construction, then present a centered real subfamily and representative profiles. The additional question of stationary quantum integrability is treated separately below.

\subsection{Fixed-energy invisibility}
Setting $\hbar=1$ and the particle mass to $1/2$, we write the
stationary Schr\"odinger operator in complex coordinates as
\begin{equation}
H=-4\partial_z\partial_{\bar z}+V(x,y)
=-\Delta+V(x,y),
\qquad z=x+\ii y.
\label{schro}
\end{equation}
Here $\partial_z=\frac12(\partial_x-\ii\partial_y)$ and
$\partial_{\bar z}=\frac12(\partial_x+\ii\partial_y)$, so
$\Delta=\partial_x^2+\partial_y^2$ is the spatial Laplacian.

We fix a positive energy
\begin{equation}
E_\ast=k^2
\end{equation}
and solve $H\psi=E_\ast\psi$. Grinevich's construction produces nonzero rational real potentials whose scattering amplitude vanishes at this energy \cite{Grinevich1986,GrinevichNovikov1985,GrinevichNovikov1995}. Thus every incident plane wave has zero scattered far-field component, even though the wave and potential can remain nontrivial near the scatterer.
At this energy, a dimensionless complex spectral parameter
$\lambda\ne 0$ labels the generalized eigenfunctions
\begin{equation}\label{eq:eigenfunctions}
\psi_\lambda(x,y)=\exp\!\left[-\frac{\ii k}{2}\left(\lambda z+\frac{\bar z}{\lambda}\right)\right]\chi_\lambda(x,y), \qquad \chi_\lambda(x,y)=1+\sum_{\jmath=1}^{4N}\frac{\varphi_{\jmath}(x,y)}{\lambda-\lambda_{\jmath}} \,\, ,
\end{equation}
which are the product of an exponential and a dressing factor $\chi_\lambda$. The latter is in turn a rational function given in terms of $N$ quartets of spectral poles $\lambda_j$. The exponential is a free plane wave that can be written as $\exp[-\ii(\kappa_x x+\kappa_y y)]$ yielding
\begin{equation}
\kappa_x=\frac{k}{2}(\lambda+\lambda^{-1}),\qquad \kappa_y=\frac{\ii k}{2}(\lambda-\lambda^{-1}),\qquad \kappa_x^2+\kappa_y^2=k^2.
\end{equation}
On the unit circle $|\lambda|=1$, the wave vector is real and $\lambda$ parametrizes the incident direction. Away from the unit circle, the wave vector is complex and the corresponding $\psi_\lambda$ are the generalized Faddeev solutions used in inverse scattering. The dressing factor $\chi_\lambda$  is computed through its residues $\varphi_{\jmath}(x,y)$, determined by Grinevich's linear system $A(x,y)\varphi(x,y)=1_{4N}$, where $1_{4N}$ is the $4N$-component vector of ones. The matrix $A(x,y)$ encodes the potential in \eqref{schro}, to which we attach a label $N$ in reference to the number of spectral poles quartets, and reads \cite{KazeykinaNovikov2011}
\begin{equation}
 A_{\imath\jmath}=\frac{1}{\lambda_{\jmath}-\lambda_{\imath}}\ (\imath\ne \jmath),\qquad A_{\imath\imath}=\frac{\ii k}{2}\left(z-\frac{\bar z}{\lambda_{\imath}^2}\right)+\gamma_{\imath}, \qquad V_N(x,y)=-\Delta\log\det A(x,y).
 \label{vfroma}
\end{equation}
Each quartet of spectral poles defines one constituent of the potential, conventionally referred to as a \emph{lump}, in the multi-soliton interpretation of these potentials. The constants $\gamma_{\imath}$ encode the spatial displacements of
these constituents. For each incident direction, the dressing factor $\chi_\lambda$ describes the local distortion of the incident plane wave induced by the potential.

The potentials \eqref{vfroma} are related to the NV hierarchy as follows. The NV equation is an integrable nonlinear evolution of a real potential $V(x,y,t)$ in two spatial dimensions, coupled to an auxiliary complex field $w(x,y,t)$. In a positive-energy normalization matching $H=-\Delta+V$, its first nontrivial flow is \cite{VeselovNovikov1984,NovikovVeselov1986,Manakov1976}
\begin{equation}
\begin{aligned}
\partial_t V
&=4\operatorname{Re}\!\left(
4\partial_z^3 V+\partial_z(Vw)-E_\ast\partial_z w
\right),
\\
\partial_{\bar z}w&=-3\partial_z V,
\qquad
w(x,y,t)\to0\quad\text{as }|z|^2\to\infty.
\label{eq:NV-flow}
\end{aligned}
\end{equation}
The constraint on the second line of \eqref{eq:NV-flow}  determines $w$ from the evolving potential, with the decay condition fixing its behavior at infinity. A third-order time-evolution operator makes this flow compatible with the fixed-energy Schr\"odinger equation (the Manakov triad L--A--B representation \cite{NovikovVeselov1986,Manakov1976}); consequently the potential evolves while the scattering problem remains at $E_\ast$. This is the two-dimensional analogue of the Korteweg--de Vries flow in its Lax-pair structure. Grinevich's rational-soliton solutions of the positive-energy NV flow yield the invisible potentials considered here \cite{Grinevich1986}. The spectral poles appearing in the rational dressing factor \eqref{eq:eigenfunctions} are the discrete scattering data characterizing these soliton solutions. Their arrangement into quartets follows from the reality and symmetry constraints imposed on the spectral data. Here, integrability of the NV evolution refers to its hierarchy of commuting flows, whose compatibility with the fixed-energy Schrödinger equation is encoded in the Manakov triad. This is distinct from the integrability of the stationary Hamiltonian studied below, which requires an additional conserved operator commuting with $H$ at arbitrary energy.

Pfaffian solutions of the NV evolution were previously studied in \cite{Ohta1992}. For the real subfamily considered here, the original $4N$ spectral poles are organized into $N$ quartets related by sign reversal and inversion. Choosing one representative $\lambda_a$ from each quartet, we define $m_a=\lambda_a^2$.
Since poles differing only by a sign have the same square, the symmetry $\lambda\mapsto-\lambda$ allows us to replace each quartet by two spectral nodes, $m_a$ and $m_a^{-1}$. We call these the reduced nodes, and refer to $(m_a,m_a^{-1})$ as a reciprocal pair, since their product is one. 
Each reciprocal pair is associated with a single lump. The $N$ original quartets thus give rise to $2N$ reduced nodes, which we label as
\begin{equation}
s_{2a-1}=m_a,\qquad s_{2a}=m_a^{-1},
\qquad a=1,\ldots,N.
\end{equation}
We use $\imath,\jmath=1,\ldots,4N$ for the original spectral poles, $i,j=1,\ldots,2N$ for the reduced nodes, and $a,b=1,\ldots,N$ for the reciprocal pairs.
In this notation, the original spectral poles and the reduced nodes take the form
\begin{equation}\label{eq:quartets-pairs}
\{\lambda_\jmath\}_{\jmath=1}^{4N}
=\bigcup_{a=1}^{N}
\underbrace{\left\{\pm m_a^{1/2},\pm m_a^{-1/2}\right\}}
_{\text{spectral quartet }a},\qquad\qquad
\{s_i\}_{i=1}^{2N}
=\bigcup_{a=1}^{N}
\underbrace{\left\{m_a,m_a^{-1}\right\}}
_{\text{reciprocal pair }a}.
\end{equation}
The original scattering data also include the constants $\gamma_\jmath$ in \eqref{vfroma}, which control the spatial positions of the constituent lumps. After reduction, we denote the corresponding diagonal offsets by $\rho_i$.
This reduction simplifies the scattering matrix and, for centered
configurations, leads to a Pfaffian representation of its determinant,
$\det A=(\operatorname{Pf}\Omega)^2$, as shown in
Appendix~\ref{app:pfaffian}.

We now introduce the $2N\times2N$ matrices $L,D,S$ by
\begin{equation}
L_{ij}=
\begin{cases}
\dfrac{2}{s_i-s_j},&i\ne j,\\[1mm]
0,&i=j,
\end{cases}
\qquad
D_{ij}=\delta_{ij}\left[
\frac{\ii k}{2}\left(\bar z-\frac{z}{s_i}\right)+\rho_i
\right],
\qquad
S_{ij}=s_i\delta_{ij}.
\end{equation}
The dimensionless offsets $\rho_i$ specify the displacements of the lump centers.
For a real reciprocal pair with physical center $z_a^{(0)}$, they are
\begin{equation}
\rho_i=-\frac{\ii k}{2}
\left(\overline{z}_a^{(0)}-\frac{z_a^{(0)}}{s_i}\right),
\qquad i=2a-1,2a.
\end{equation}

A common displacement of all lumps changes only the overall position of the otherwise unchanged potential; different displacements change their relative arrangement and produce genuinely different potentials.
We now restrict to configurations in which all constituent centers coincide and translate their common position to the origin, so $\rho_i=0$. As shown in Appendix~\ref{app:BD}, this restriction is also necessary for quadratic integrability within the regular positive branch with distinct spectral pairs.
The matrix then reduces to
\begin{equation}
D_{ij}=\delta_{ij}\frac{\ii k}{2}\left(\bar z-\frac{z}{s_i}\right).
\end{equation}
The Grinevich potentials are then obtained via the associated $4N\!\times\!4N$ skew-symmetric matrix
\begin{equation}
\Omega(x,y)=
\begin{pmatrix}
L&D\\
-D&\Theta
\end{pmatrix} \,\, ,
\qquad \qquad 
\Theta=-\frac12(SL+LS) \,\, .
\end{equation}
For the real spectral data considered here, its Pfaffian can be normalized to be real, so $\det\Omega=(\operatorname{Pf}\Omega)^2$ is positive wherever it is nonzero. We define $\tau_N(x,y)$ as its real polynomial square root, up to a nonzero factor depending only on the spectral data. The potential in \eqref{vfroma}  is then given directly by
\begin{equation}
\det A=\det\Omega=C\,\tau_N(x,y)^2,
\qquad
V_N(x,y)=-\Delta\log\det\Omega(x,y)
=-2\Delta\log|\tau_N(x,y)|,
\end{equation}
where the Laplacian $\Delta$ acts on the physical coordinates and $C>0$ is independent of $x$ and $y$; its value does not affect the potential. The absolute value around $\tau_N$ allows either sign choice for the polynomial square root. Since $\tau_N$ is polynomial, its logarithmic Laplacian is rational and, on the regular real branches (for which $\tau_N$ has no zeros on $\mathbb{R}^2$), the potential is nonsingular and decays at infinity. Thus, fixed-energy invisibility holds for generic admissible spectral data before any integrability condition is imposed. The logarithmic representation of the potential in terms of $\tau_N$
is characteristic of the tau-function formulation of integrable
soliton hierarchies, such as KdV and KP \cite{Hirota2004}.

Before discussing integrability, we first examine examples of Grinevich potentials. Each comparison is made at a fixed invisibility energy, even though the near-field shapes can be very different. The purpose of this section is only to display that variety. We deliberately postpone the question of which members of the family possess an additional integral of motion.

\subsection{One lump: the elementary anisotropic scatterer}

The simplest real configuration is generated by a single quartet.  In the centered case the $\tau$-function reads
\begin{equation}\label{eq:tau1}
\tau_1(x,y)
=
1+\frac{x^2}{\ell_x^2}+\frac{y^2}{\ell_y^2},
\end{equation}
so that
\begin{equation}
V_1(x,y)
=
-2\Delta\log\tau_1 .
\label{eq:one_lump_general}
\end{equation}
The elementary lump is therefore already anisotropic: its shape is controlled by the ratio $\ell_x/\ell_y$, which in turn depends on the spectral parameters.

For example, we consider the centered reciprocal pole quartet $\lambda=\{\pm\sqrt{3},\,\pm1/\sqrt{3}\}$, corresponding to the reduced spectral parameter $m_1=3$. Choosing the invisibility wavenumber so that  $k^2=E_\ast=45/16$ gives the particularly simple representative with small integer coefficients
\begin{equation}
\tau_1=1+x^2+4y^2 ,
\end{equation}
which gives
\begin{equation}
V_1(x,y)
=
-\frac{4(5+3x^2-12y^2)}
{(1+x^2+4y^2)^2}.
\label{eq:one_lump_simple}
\end{equation}
For this choice of $k$, the semiaxis squares are $\ell_x^2=1$ and $\ell_y^2=1/4$, so the elliptic focal length satisfies $\ell^2=\ell_x^2-\ell_y^2=3/4$.

\begin{figure}[t]
\centering
\includegraphics[width=0.32\linewidth]{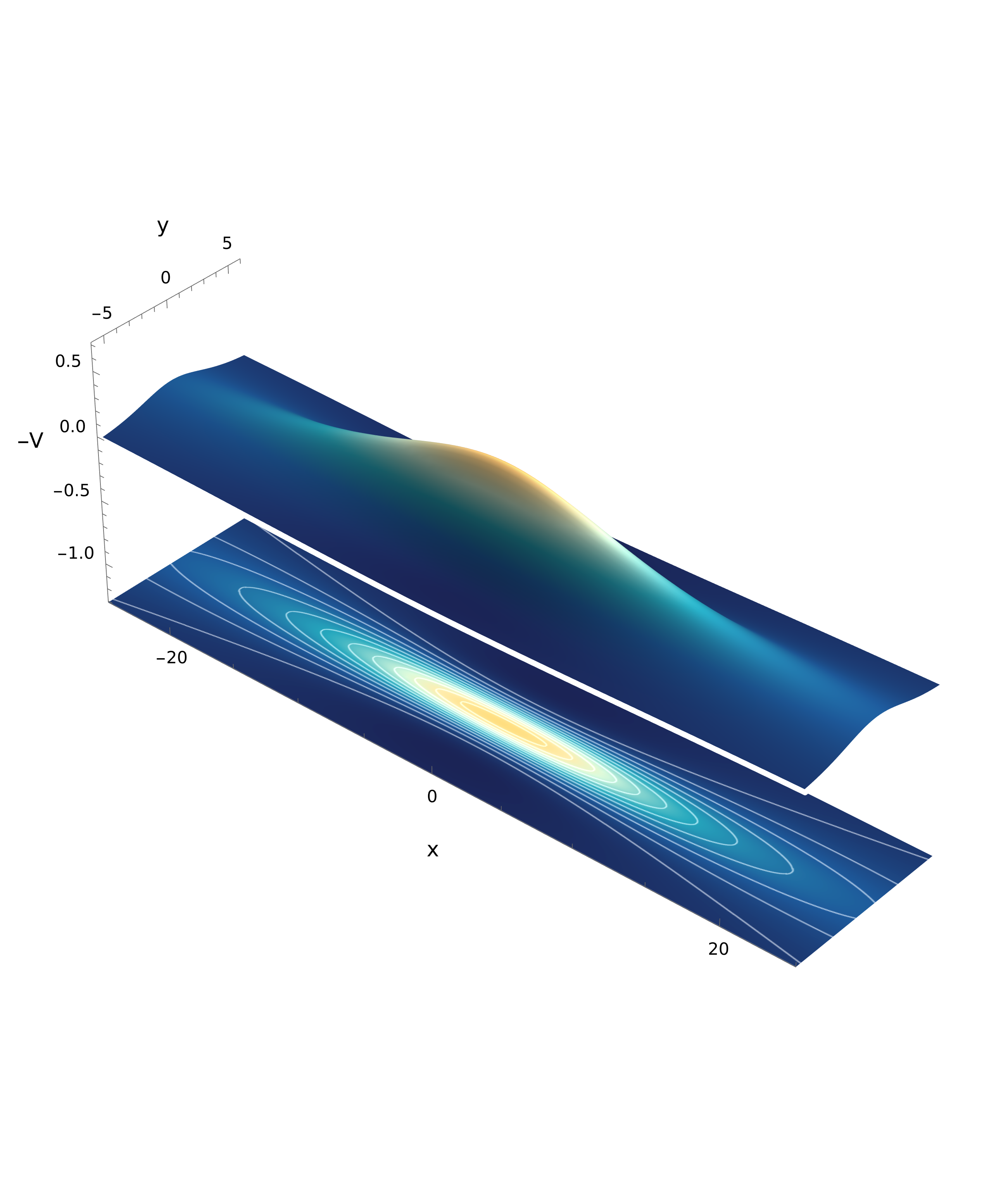}\hfill
\includegraphics[width=0.32\linewidth]{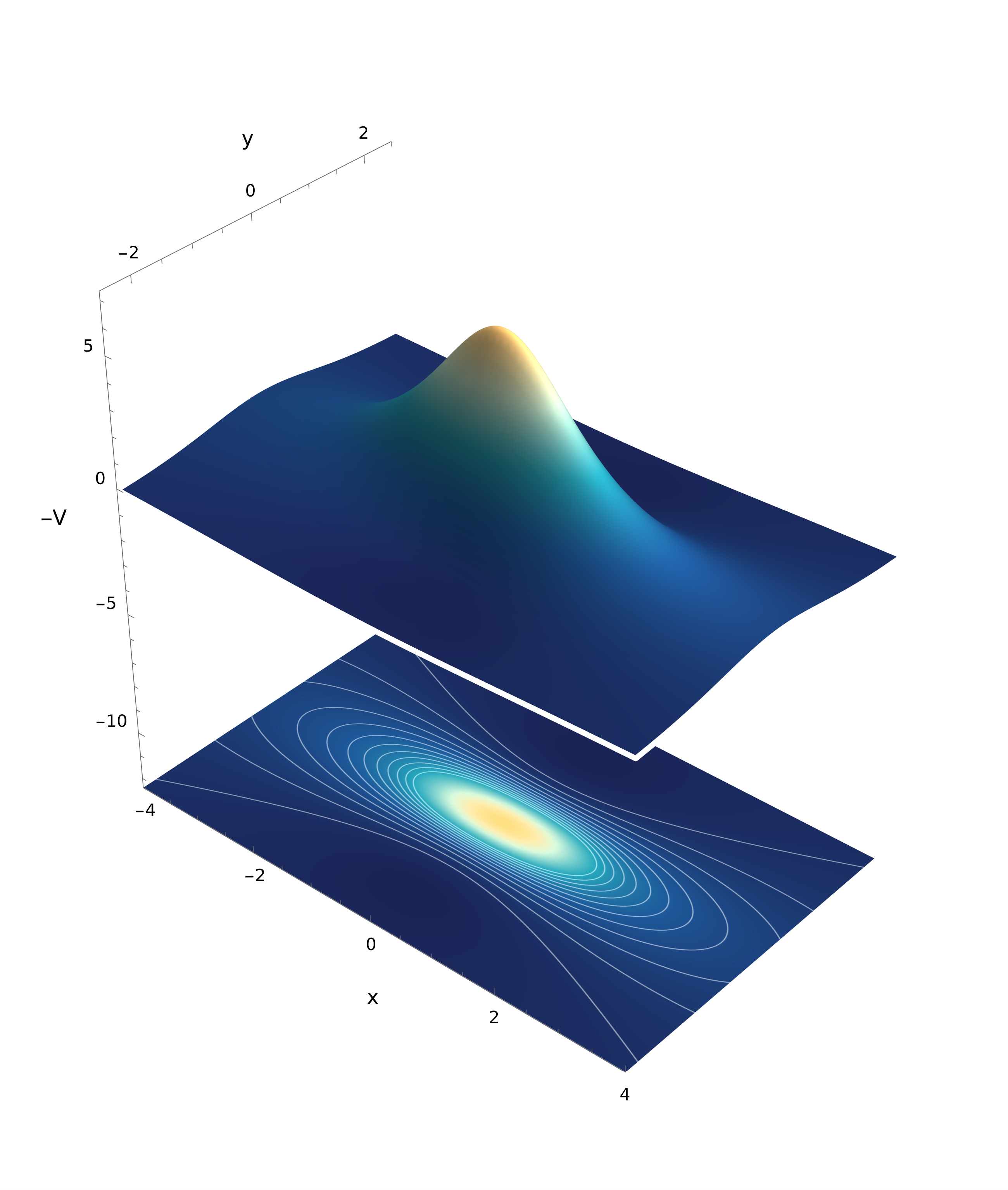}\hfill
\includegraphics[width=0.32\linewidth]{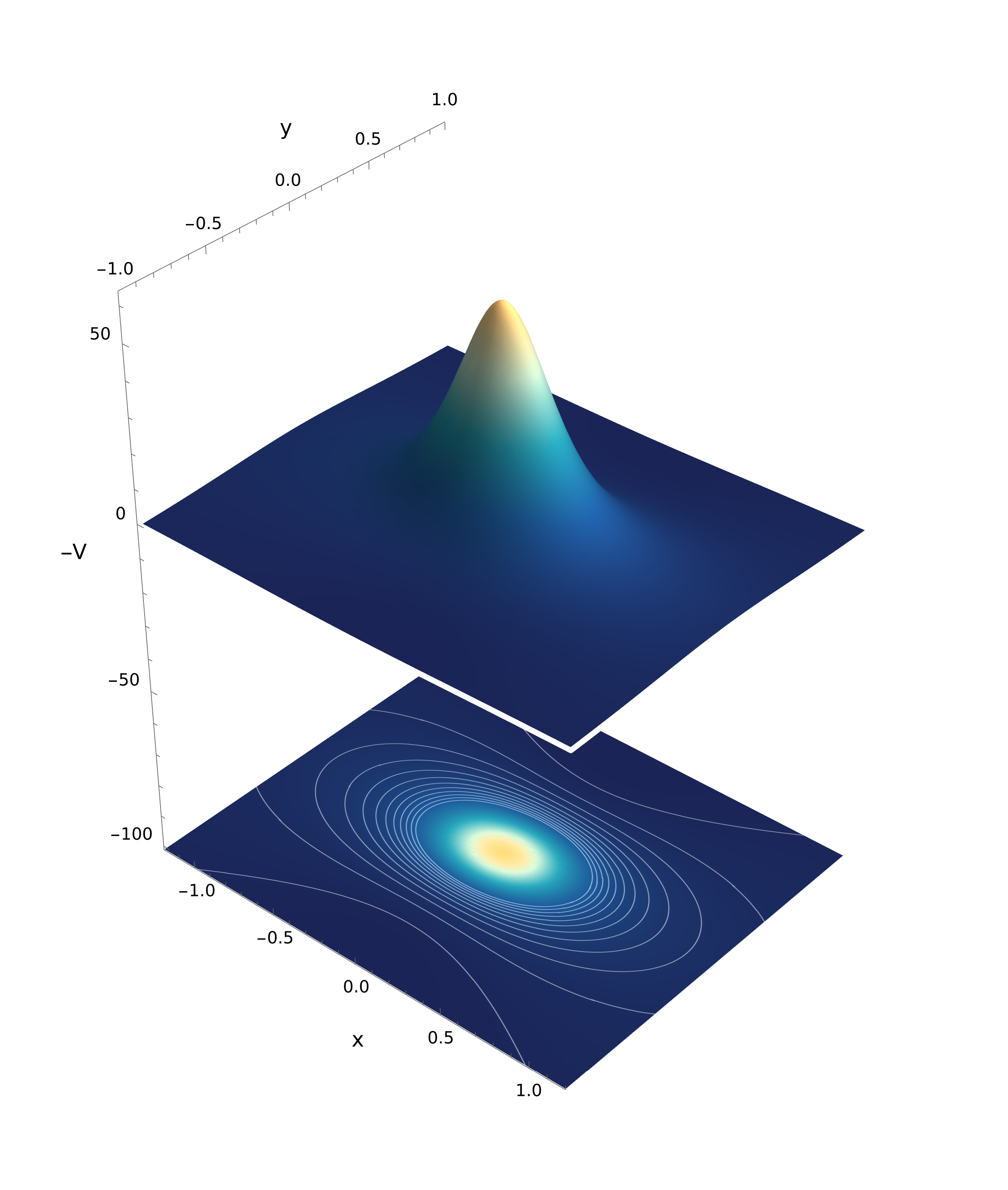}
\caption{
Representative centered one-lump Grinevich potentials at the same transparency energy $E_\ast=1$, displayed as surfaces of $-V$ with contour projections. From left to right, the spectral parameters are $m=1.5$, $m=3$, and $m=8$, corresponding to geometric eccentricities $0.980$, $0.866$, and $0.629$, respectively. Increasing $m$ produces progressively less elongated profiles, while preserving exact fixed-energy invisibility.}
\label{fig:one_lump_family}
\end{figure}

Figure~\ref{fig:one_lump_family} shows several one-lump potentials with different spectral parameters, normalized at $E_\ast=1$.  The same invisible building block can interpolate from relatively broad profiles to strongly elongated elliptic structures.

\subsection{Two lumps: symmetry differs from integrability}\label{sec:two-lumps}

With two quartets, the geometry becomes substantially richer even when both centers are fixed at the origin. We illustrate this with three centered configurations at the same invisibility wavenumber $k=1$.

\begin{figure}[t]
    \centering
    \includegraphics[width=0.32\textwidth]{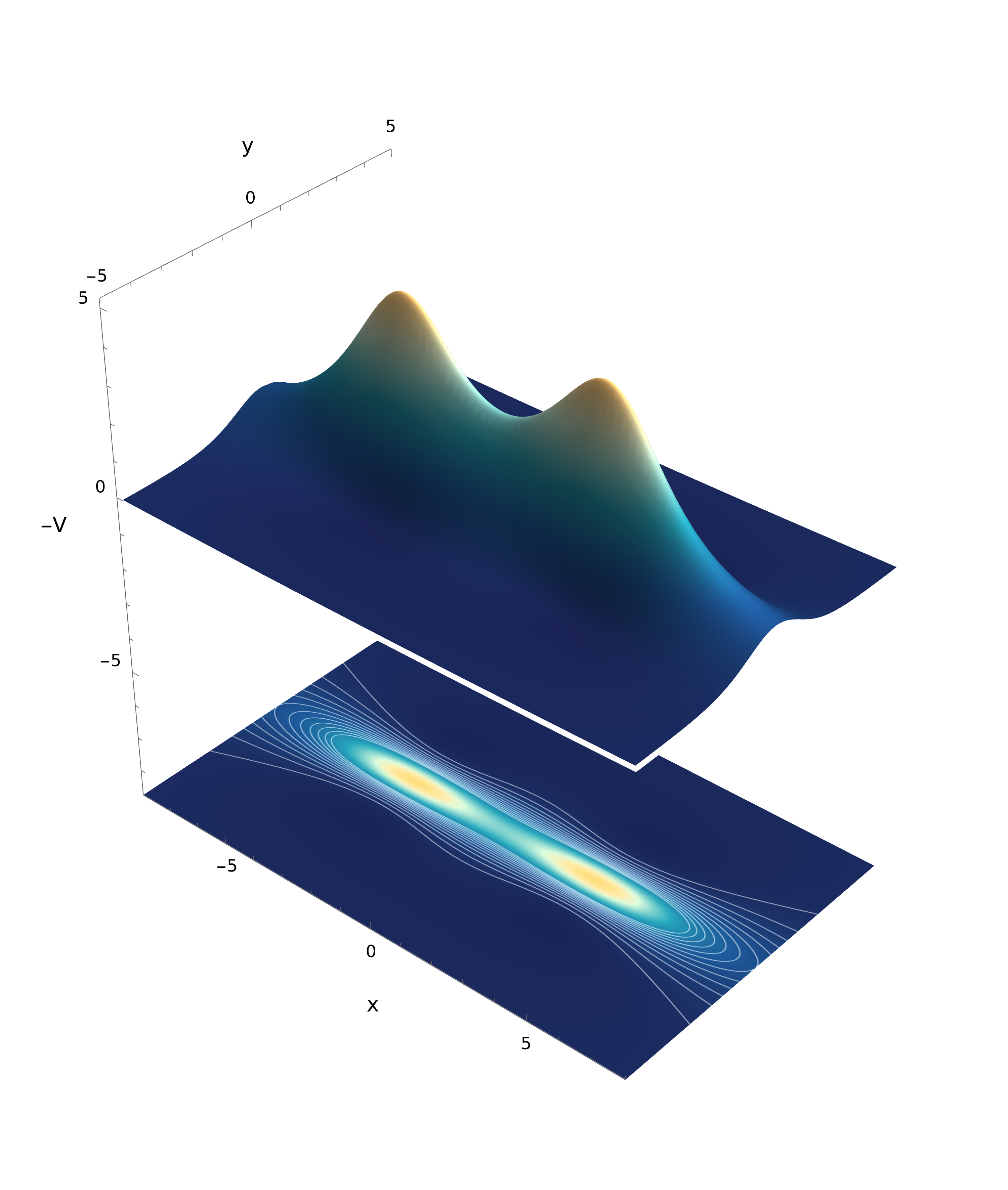}\hfill
    \includegraphics[width=0.32\textwidth]{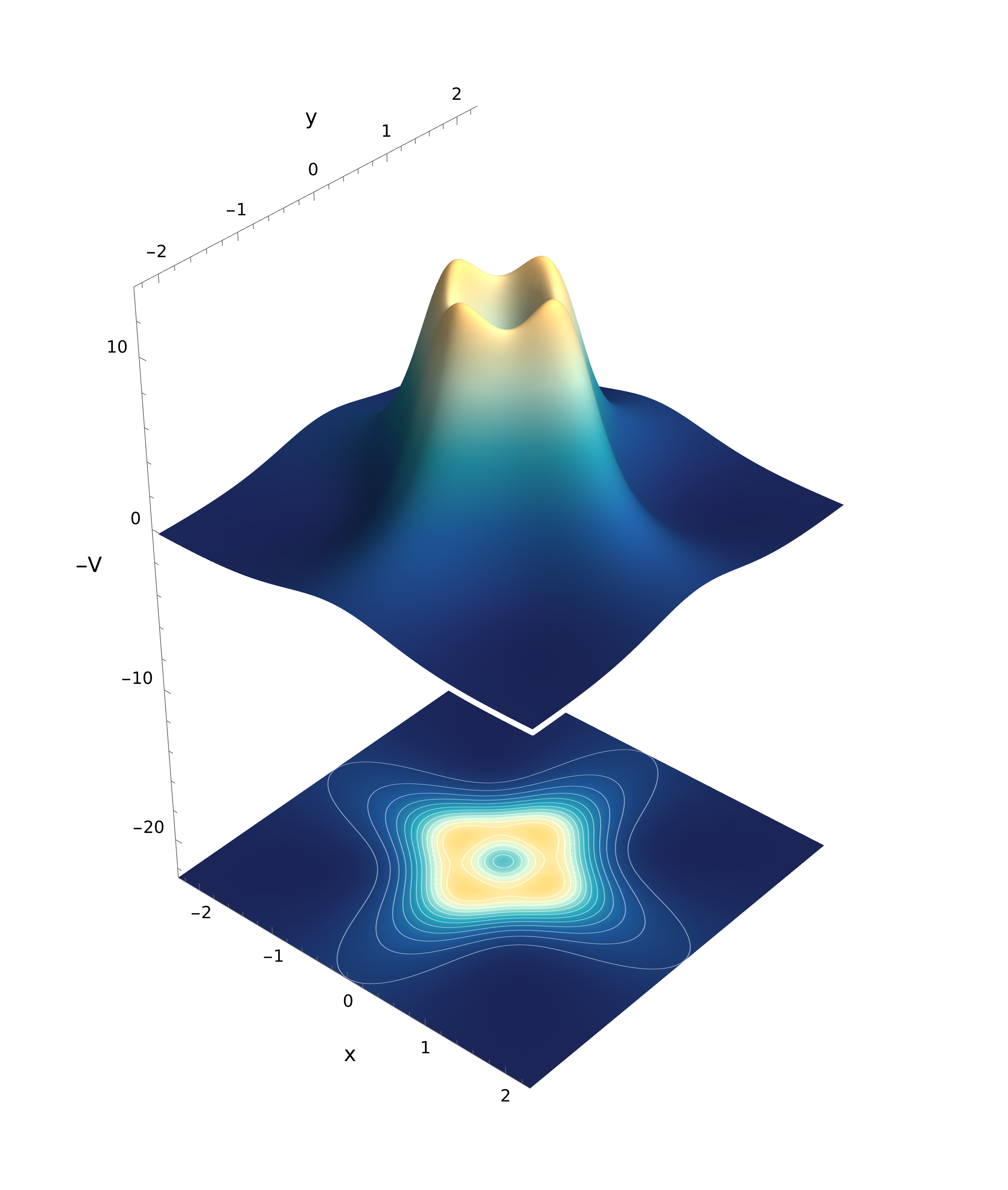}\hfill
    \includegraphics[width=0.32\textwidth]{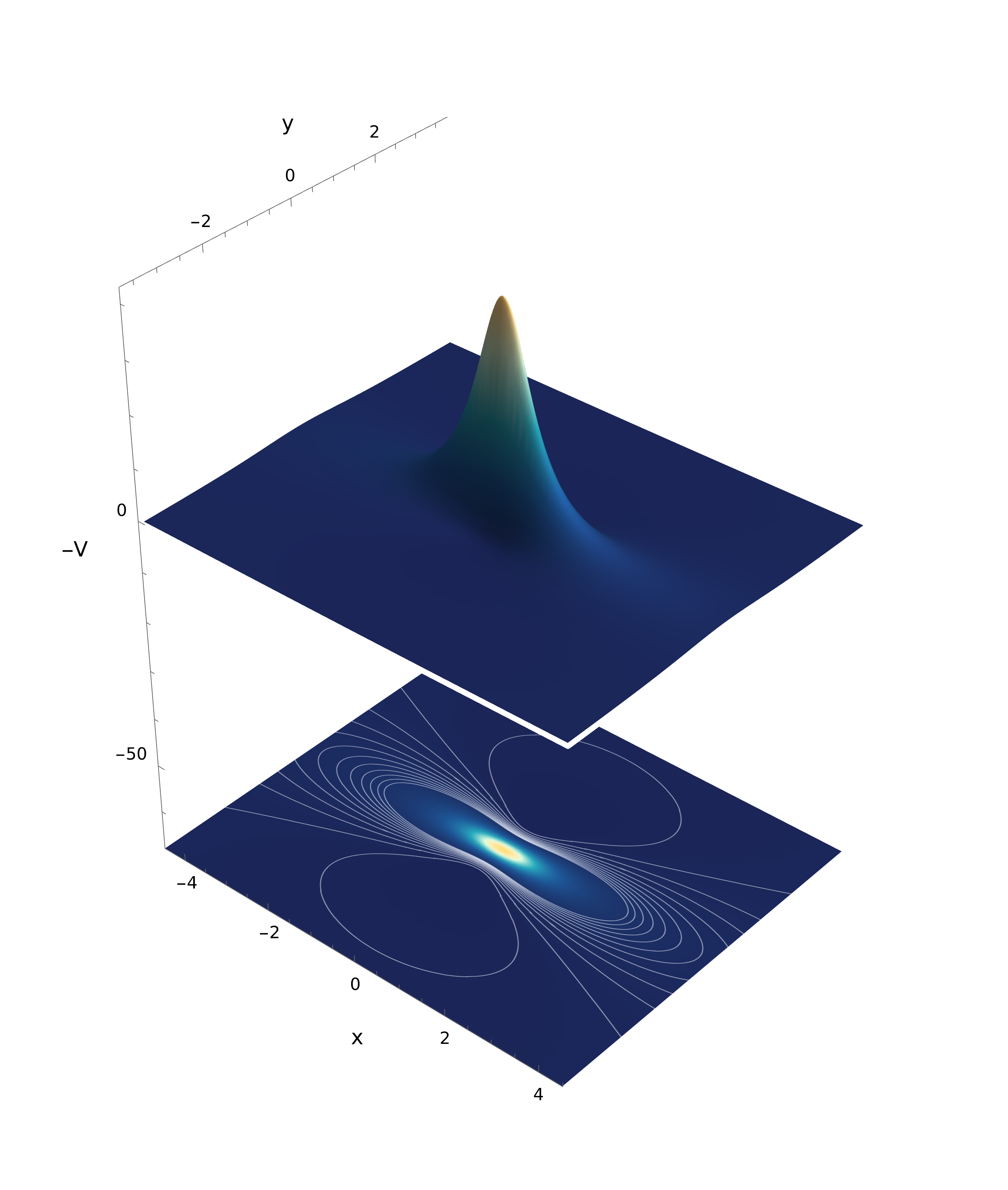}
    \caption{
    Three centered two-lump Grinevich potentials at the transparency energy $E_\ast=1$, displayed as surfaces of $-V$ with contour projections. Left: the generic real configuration with $m_1=2$ and $m_2=5$. Center: the $D_4$-symmetric configuration with $m_1=4$ and $m_2=-4$, defined in
    \eqref{eq:D4tau_sec2}. Right: the common-focal integrable configuration with
    common focal length $\ell\simeq 0.71278$, discussed in Section~\ref{sec:integrable-examples}. All three potentials are invisible at the same energy, but only the common-focal configuration admits an additional quadratic integral.}
    \label{fig:two_lump_comparison}
\end{figure}

For a generic configuration of two real quartets, we may choose $m_1=2$ and $m_2=5$.
Setting all diagonal offsets to zero gives a potential with reflection
symmetry about both coordinate axes. 
Explicitly,
\begin{equation}
\tau_{\mathrm{gen}}(x,y)
=x^4+\frac{45}{4}x^2y^2+\frac{81}{4}y^4 -\frac{38035}{5184}x^2+\frac{120685}{576}y^2
+\frac{3403625}{13122}.
\end{equation}
The corresponding potential is plotted in the left panel of Fig.~\ref{fig:two_lump_comparison}.

As a contrasting example, two centered orthogonal quartets
$m_1=4$, $m_2=-4$ give the explicitly $D_4$-symmetric polynomial
\begin{equation}
\tau_{D_4}
=
x^4+y^4
+\frac{706}{225}x^2y^2
+\frac{8421376}{14630625}(x^2+y^2)
+\frac{582093930496}{951356390625},
\label{eq:D4tau_sec2}
\end{equation}
The corresponding potential is shown in the center panel of Fig.~\ref{fig:two_lump_comparison}.

A further example involving two centered real quartets, which we develop in Section~\ref{sec:integrable-examples}, is the common-focal configuration
\begin{equation}
\tau_{\mathrm{cf}}(x,y)
=
1+\frac{x^2+cy^2}{\ell^2}
+\frac{1}{\ell^4}
\left(\frac{x^4}{c+2}+x^2y^2+y^4\right),
\quad
\ell^2=\frac{(c+1)(c^3-c^2-6c-24)}{8(c^2-4)}.
\end{equation}
Here $c\simeq 4.2971$ is the root with $c>4$ of $c^4-2c^3-5c^2-20c-4=0$.
This potential is tuned to be integrable and is shown in the right panel of Fig.~\ref{fig:two_lump_comparison}.

All three configurations are invisible at $E_\ast=1$, yet their potential profiles have different numbers of local minima and different discrete symmetries. In particular, the $D_4$-symmetric configuration does not admit an independent quadratic integral, whereas the common-focal configuration is integrable despite having less symmetry. This comparison shows that discrete symmetry alone does not determine integrability.

The number of lumps need not coincide with the number of local minima. The integrated strength of the potential nevertheless determines the lump number $N$. At large $|z|$, the leading term of $\tau_N$ is homogeneous of degree $2N$, so $|z|\,\partial_{|z|}\log|\tau_N|\to 2N$. Applying the divergence theorem to $V_N=-2\Delta\log|\tau_N|$ on a disk gives
\begin{equation}
\lim_{R\to\infty}\int_{|z|^2\leq R^2} V_N(x,y)\,dx\,dy=-8\pi N.
\label{eq:integrated-strength}
\end{equation}
The disk cutoff specifies how the conditionally convergent integral is taken. With this prescription, the first Born approximation gives a nonzero forward-scattering amplitude, whereas the exact amplitude vanishes in every direction at $E_\ast$.

Vanishing far-field scattering does not imply that the wave is locally free. At the invisible energy, the density, phase, and probability current can all remain nontrivial near the potential. These near-field observables therefore complement the potential profiles shown here.

This comparison raises a more restrictive question: which invisible scatterers also admit an additional conserved quantity at arbitrary energy? The next sections address this question, beginning with the one-lump case, then considering a common-focal two-lump example, and finally identifying the condition that extends to arbitrary $N$ in Section~\ref{sec:allN-integrability}.

\section{Quadratic integrability for one and two lumps}
\label{sec:integrable-examples}

Fixed-energy invisibility allows many spatial profiles, but does not by itself guarantee an additional conserved quantity. We now seek spectral parameter choices for which the stationary Hamiltonian has an independent quadratic integral $Q$ satisfying $[H,Q]=0$ at every Schr\"odinger energy. We begin with one lump and then an exact two-lump example. In each case we demonstrate separation directly from the potential and only afterward compare the geometry of the quadratic factors.

We use $p_x=-\ii\partial_x$, $p_y=-\ii\partial_y$, and $L_z=-\ii(x\partial_y-y\partial_x)$ for the Cartesian momentum and angular momentum operators.

\subsection{One lump: direct elliptic separation}

The one-lump potential obtained from \eqref{eq:tau1} is centered and anisotropic, with reflection symmetry about its principal axes. This motivates searching for separation in a centered orthogonal coordinate system. Among the standard possibilities, we try the elliptic coordinates ansatz
\begin{equation}
x=\ell\sinh\xi\,\sin\eta,
\qquad
y=\ell\cosh\xi\,\cos\eta,
\label{eq:elliptic-coordinates-one}
\end{equation}
where the focal parameter $\ell$ is initially undetermined. As we shall see, choosing $\ell^2=\ell_x^2-\ell_y^2$ leads to an exact factorization of the $\tau$-function and hence to elliptic separation.

The flat-space Laplacian then becomes
\begin{equation}
\Delta=
\frac{\partial_\xi^2+\partial_\eta^2}
{\ell^2\bigl(\sinh^2\xi+\sin^2\eta\bigr)}.
\label{eq:laplacian-elliptic-one}
\end{equation}
We define
\begin{equation}
q_1=\log m_1=\log\frac{\ell_x+\ell_y}{\ell_x-\ell_y},
\qquad
\cosh\frac{q_1}{2}=\frac{\ell_x}{\ell},
\qquad
\sinh\frac{q_1}{2}=\frac{\ell_y}{\ell}.
\end{equation}
such that substitution into \eqref{eq:tau1} yields
\begin{equation}
\tau_1(\xi,\eta)\propto
\left(
\sinh^2\xi+\cosh^2\frac{q_1}{2}
\right)
\left(
\cosh^2\frac{q_1}{2}-\sin^2\eta
\right).
\label{eq:tau1-elliptic-factorization}
\end{equation}
The overall proportionality factor is independent of $\xi$ and $\eta$ and therefore plays no role in $V_1=-2\Delta\log\tau_1$. 

Crucially, \eqref{eq:tau1-elliptic-factorization} expresses $\tau_1$ as the product of a function of $\xi$ and a function of $\eta$.  Taking the logarithm turns this product into a sum, and the potential consequently acquires the St\"ackel form
\begin{equation}
V_1(\xi,\eta)=\frac{U_1(\xi)+\widetilde U_1(\eta)}{\ell^2\bigl(\sinh^2\xi+\sin^2\eta\bigr)},
\label{eq:V1-separated}
\end{equation}
where the radial potential $U_1$ and the angular potential $\widetilde U_1$ are sums of hyperbolic and trigonometric P\"oschl--Teller terms, respectively,
\begin{align}
U_1(\xi) &= -2\left[\sech^2\!\left(\xi-\frac{q_1}{2}\right)+\sech^2\!\left(\xi+\frac{q_1}{2}\right)\right], \nonumber\\ 
\widetilde U_1(\eta) &= 2\left[\sec^2\!\left(\eta-\frac{\ii q_1}{2}\right)+\sec^2\!\left(\eta+\frac{\ii q_1}{2}\right)\right].
\end{align}

This form makes the separation mechanism explicit.  Once the Schr\"odinger equation is multiplied by the common metric factor $\ell^2(\sinh^2\xi+\sin^2\eta)$, all terms depending on $\xi$ and $\eta$ separate.  The original two-dimensional problem is therefore reduced to two one-dimensional equations: the radial elliptic sector is dressed by two real P\"oschl--Teller wells located at $\xi=\pm q_1/2$, while the angular sector contains the corresponding complex-conjugate poles at $\eta=\frac{\pi}{2}\pm\frac{\ii q_1}{2}\pmod{\pi}$.

This structure is reminiscent of the one-dimensional reflectionless potentials mentioned in the Introduction: in that context, each individual $-2\operatorname{sech}^2$ term is a one-soliton P\"oschl--Teller potential. The analogy is nevertheless limited, since the separated equations contain additional energy-dependent terms, and a superposition of P\"oschl--Teller wells is not generically reflectionless. Thus the fixed-energy invisibility of the original two-dimensional potential remains a distinct property of the Grinevich construction.

The elliptic separation has an equivalent formulation in terms of quadratic conserved quantities. To display the conserved operators explicitly, we now specialize to the representative \eqref{eq:one_lump_simple}, for which $\ell_x=1$, $\ell_y=1/2$, $\ell^2=\ell_x^2-\ell_y^2=3/4$, and $q_1=\log 3$. In Cartesian coordinates the two commuting operators are
\begin{align}
H_1^x &= p_x^2-\frac{L_z^2}{\ell^2}+\frac{4x^2(5x^2-4y^2+7)}{(1+x^2+4y^2)^2}-4, \\
H_1^y &= p_y^2+\frac{L_z^2}{\ell^2}+\frac{16y^2(11x^2+20y^2+13)}{(1+x^2+4y^2)^2}-16.
\label{eq:Hxy-one-lump}
\end{align}
Their form confirms a posteriori the appropriateness of the elliptic coordinates introduced above. Indeed, the second-order part of $\ell^2 H_1^y$ is $L_z^2+\ell^2 p_y^2$, which corresponds to the characteristic Killing tensor of confocal elliptic coordinates with foci at $(0,\pm\ell)$. This agrees with the general classification of second-order symmetries and orthogonal separable systems~\cite{KalninsMiller1980,MillerPostWinternitz2013}.
Their sum recovers the physical Hamiltonian, while their difference gives the independent quadratic integral associated with separation in elliptic coordinates,
\begin{equation}
H_1=H_1^x+H_1^y,\qquad Q_1=H_1^x-H_1^y,\qquad [H_1,Q_1]=0.
\label{eq:symmetric-one-lump}
\end{equation}
Although $H_1^x$ contains an explicit $p_x^2$ term and $H_1^y$ an explicit $p_y^2$ term, their sum is $H_1$, so either operator determines the same elliptic separation constant at fixed energy.

\subsection{Two lumps: an explicit separated example}

The two-lump sector is the first case in which invisibility and integrability genuinely become different properties. Generic centered two-quartet Grinevich potentials remain invisible at the prescribed energy, but need not admit a quadratic integral.  We now return to the common-focal configuration introduced in Section~\ref{sec:two-lumps} and shown in the right panel of Fig.~\ref{fig:two_lump_comparison}.
We explain how this particular integrable example can be constructed by reverse engineering.
Inspired by the one-lump example we seek factorization of the $\tau$-function into two confocal quadratic factors, then require their product to agree with the centered Grinevich Pfaffian. The general mechanism behind this special choice will be addressed only in Section~\ref{sec:allN-integrability}.

We consider two real reciprocal spectral pairs $m_1,m_1^{-1}$ and $m_2,m_2^{-1}$, with $m_1,m_2>1$ and vanishing displacement parameters. It is convenient to introduce
\begin{equation}
 a=\left(\frac{m_1-1}{m_1+1}\right)^2,
 \qquad
 b=\left(\frac{m_2-1}{m_2+1}\right)^2,
 \qquad 0<a,b<1.
 \label{eq:two-lump-ab-spectral}
\end{equation}
The ratio of the $y^2$ and $x^2$ coefficients in an elementary one-quartet factor is $1/a$ or $1/b$, respectively. Guided by the one-lump separation, we test whether the two-quartet polynomial can be the product of two such factors with the same focal length $\ell$. In dimensionless coordinates $X=x/\ell$, $Y=y/\ell$, the natural ansatz is
\begin{equation}
 \tau_2(X,Y)=
 \left(1+(1-a)X^2+\frac{1-a}{a}Y^2\right)
 \left(1+(1-b)X^2+\frac{1-b}{b}Y^2\right).
 \label{eq:two-lump-confocal-ansatz}
\end{equation}
A family of ellipses is confocal if all its members share the same two foci. For both quadratic factors in \eqref{eq:two-lump-confocal-ansatz}, the squared semiaxis parameters differ by the same amount $\ell^2$. By the one-lump result, both factors therefore separate in the same elliptic coordinate system, whose coordinate ellipses have foci at $(0,\pm\ell)$. In this sense the ansatz is confocal by construction. It remains to determine whether this product can arise from Grinevich scattering data.

To obtain a particularly simple example, we make the additional choice $a+b=1$ and set $M=ab$. This is a convenient restriction for the example, not a general condition for integrability. The ansatz then becomes
\begin{equation}
 \tau_2=
 \left(1+bX^2+\frac{b}{a}Y^2\right)
 \left(1+aX^2+\frac{a}{b}Y^2\right).
 \label{eq:tau2-factorized}
\end{equation}
Introducing
\begin{equation}
 c=\frac{a}{b}+\frac{b}{a}=\frac{1}{M}-2,
 \label{eq:two-lump-c-definition}
\end{equation}
we immediately obtain the compact quartic
\begin{equation}
\tau_2(X,Y)
=
1+X^2+cY^2+\frac{X^4}{c+2}+X^2Y^2+Y^4.
\label{eq:tau2-compact}
\end{equation}

It remains to check that this deliberately factorized polynomial is an actual centered Grinevich $\tau$-function. The check can be made directly from the two-quartet Pfaffian of Section~\ref{sec:grinevich}. To display the comparison, we write $\widehat x=kx$ and $\widehat y=ky$, so that the Pfaffian coefficients are independent of the chosen spatial scale. For $a+b=1$, normalizing the coefficient of $\widehat x^4$ to one gives
\begin{equation}
 \tau_2^{\mathrm{Pf}}\propto
 \widehat x^4+\frac{\widehat x^2\widehat y^2+\widehat y^4}{M}
 +h_x(M)\widehat x^2+h_y(M)\widehat y^2+h_0(M),
 \label{eq:two-lump-pf-coefficients}
\end{equation}
where direct expansion yields
\begin{equation}
 \begin{aligned}
 h_x(M)&=\frac{1-7M+11M^2-12M^3}{4M^2(1-4M)},\\
 h_y(M)&=\frac{1-6M+22M^2-24M^3}{4M^2(1-4M)},\\
 h_0(M)&=\frac{(1+12M)(2-7M+12M^2)}{16(1-4M)^2}.
 \end{aligned}
 \label{eq:two-lump-h-functions}
\end{equation}
The ansatz, normalized in the same way, has these three coefficients equal to $(k\ell)^2/M$, $c(k\ell)^2/M$, and $(k\ell)^4/M$, respectively. Coefficient matching therefore requires
\begin{equation}
 (k\ell)^2=M\,h_x(M),
 \qquad h_y(M)=c\,h_x(M),
 \qquad h_0(M)=M\,h_x(M)^2.
 \label{eq:two-lump-matching}
\end{equation}
The first equation fixes the focal scale. Using $c=M^{-1}-2$, the second reduces to
\begin{equation}
 48M^4-56M^3+31M^2-10M+1=0.
 \label{eq:two-lump-p-equation}
\end{equation}
The constant-term condition in \eqref{eq:two-lump-matching} is then automatically satisfied; in fact $h_0-M h_x^2=(h_y-c h_x)/4$. Equivalently, in terms of $c$, we recover the constraint already
encountered in Section~\ref{sec:two-lumps},
\begin{equation}
 c^4-2c^3-5c^2-20c-4=0.
 \label{eq:c-two-lump}
\end{equation}
Since $c>2$ by \eqref{eq:two-lump-c-definition} for distinct
positive $a$ and $b$, the only admissible root is $c\simeq 4.2971$. The two parameters can then be reconstructed explicitly as
\begin{equation}
 d=\sqrt{\frac{c-2}{c+2}},
 \qquad
 a=\frac{1-d}{2},\quad b=\frac{1+d}{2},
 \qquad
 m_1=\frac{1+\sqrt a}{1-\sqrt a},\quad
 m_2=\frac{1+\sqrt b}{1-\sqrt b},
 \label{eq:two-lump-reconstructed-data}
\end{equation}
Direct evaluation of the Pfaffian therefore reproduces \eqref{eq:tau2-compact}, up to an irrelevant overall factor. We have thus constructed a particular centered two-lump Grinevich potential that is both invisible and confocally separable. This example does not represent the generic two-lump configuration. To make this separation explicit, we consider the corresponding potential
\begin{equation}
 V_2=-\frac{2}{\ell^2}
 \left(\partial_X^2+\partial_Y^2\right)\log\tau_2.
\end{equation}
We introduce elliptic coordinates with the same focal length,
\begin{equation}
 x=\ell\sinh\xi\,\sin\eta,
 \qquad
 y=\ell\cosh\xi\,\cos\eta.
 \label{eq:elliptic-two}
\end{equation}
The Laplacian has the same form as in the one-lump example,
\begin{equation}
 \Delta=\frac{\partial_\xi^2+\partial_\eta^2}
 {\ell^2(\sinh^2\xi+\sin^2\eta)}.
\end{equation}
As in the one-lump case, we write $q_j=\log m_j$, so that
$a=\tanh^2(q_1/2)$ and $b=\tanh^2(q_2/2)$, and each
quadratic factor in \eqref{eq:tau2-factorized} separates as
\begin{equation}
 T_j\propto
 \left(\sinh^2\xi+\cosh^2\frac{q_j}{2}\right)
 \left(\cosh^2\frac{q_j}{2}-\sin^2\eta\right),
 \qquad j=1,2.
\end{equation}
Consequently the full $\tau$-function factorizes into a purely $\xi$-dependent part and a purely $\eta$-dependent part, and the potential takes the St\"ackel form
\begin{equation}
 V_2(\xi,\eta)=
 \frac{U_2(\xi)+\widetilde U_2(\eta)}
 {\ell^2(\sinh^2\xi+\sin^2\eta)},
 \label{eq:V2-separated}
\end{equation}
where the two spectral parameters $q_1$ and $q_2$ determine the shifts in both potentials,
\begin{equation}\label{eq:2-lump-separated-potentials}
 U_2(\xi)=-2\sum_{j=1}^2\sum_{\pm}\sech^2\!\left(\xi\pm\frac{q_j}{2}\right),\qquad
 \widetilde U_2(\eta)=2\sum_{j=1}^2\sum_{\pm}\sec^2\!\left(\eta\pm\frac{\ii q_j}{2}\right).
\end{equation}
Each lump contributes two shifted hyperbolic wells to the radial equation and a conjugate pair of trigonometric terms to the angular equation. Both pairs of shifts refer to the same elliptic coordinate system.

As in the one-lump case, the conserved operators can be written in Cartesian coordinates as
\begin{align}
 H_2^x &=p_x^2-\frac{L_z^2+W_2^x(X,Y)}{\ell^2},\label{eq:Q2x-exact}\\
 H_2^y &=p_y^2+\frac{L_z^2+W_2^y(X,Y)}{\ell^2}.\label{eq:Q2y-exact}
\end{align}
The scalar terms are sums of the contributions from the two quadratic
factors in \eqref{eq:tau2-factorized},
\begin{equation}
 W_2^x=\mathcal W_{b,b/a}^x+\mathcal W_{a,a/b}^x+4,
 \qquad
 W_2^y=\mathcal W_{b,b/a}^y+\mathcal W_{a,a/b}^y-4c.
\end{equation}
For a single factor $T_{u,v}=1+uX^2+vY^2$, with $v-u=uv$, the contributions are
\begin{align}
 \mathcal W_{u,v}^x
 &=\frac{4X^2(u-v)}{v\,T_{u,v}^{\,2}}
 \left[3u+v+u(u+v)X^2+v(3u-v)Y^2\right],
 \label{eq:Wx-building-block}\\
 \mathcal W_{u,v}^y
 &=\frac{4Y^2(v-u)}{u\,T_{u,v}^{\,2}}
 \left[u+3v-u(u-3v)X^2+v(u+v)Y^2\right].
 \label{eq:Wy-building-block}
\end{align}
The scalar terms depend only on $X,Y$ and the algebraic parameters
$a,b$. The two operators commute and obey
\begin{equation}
 H_2=H_2^x+H_2^y,\qquad Q_2=H_2^x-H_2^y,\qquad [H_2,Q_2]=0.
 \label{eq:symmetric-two-lump}
\end{equation}
The coefficient of $L_z^2$ in each operator is fixed by the focal length shared by the two quadratic factors. We have found one nontrivial spectral configuration for which both invisibility and elliptic separation hold. The natural next question is whether the construction can be extended and characterized for arbitrary $N$, which is the subject of Section~\ref{sec:allN-integrability}.

\section{\texorpdfstring{All-$N$ integrability and separation}{All-N integrability and separation}}
\label{sec:allN-integrability}

The two-lump example suggests a common focal length for a product of quadratic factors. For arbitrary $N$, the centered scattering matrix determines a focal parameter for each reciprocal pair. We show that equality of these parameters gives one quadratic factor per pair and an elliptic coordinate system shared by all of them. Section~\ref{sec:mechanism} establishes the converse for generic regular data.

\subsection{Common-focal factorization and elliptic separation}
\label{sec:common-focal-separation}

We consider the regular branch $m_a>1$ and define
\begin{equation}\label{eq:udef}
 u_a=m_a+m_a^{-1},\qquad \Delta_a=u_a^2-4.
\end{equation}
To each reciprocal pair we associate the focal parameter
\begin{equation}\label{eq:focal-parameters}
 {\cal F}_a=\frac{u_a}{\Delta_a^2}
 +\sum_{b\ne a}\frac{u_a u_b+u_b^2-8}{(u_a-u_b)^3}.
\end{equation}
The first term is the contribution of the reciprocal partner; each summand is the contribution of another pair. Suppose that all pairs select the same focal length $\ell>0$, in the sense that
\begin{equation}\label{eq:common-focal-condition}
 {\cal F}_1=\cdots={\cal F}_N=\frac{\nu^2}{8}=\frac{k^2\ell^2}{32},
 \qquad \nu=\frac{k\ell}{2}.
\end{equation}
Appendix~\ref{app:pfaffian} derives the resulting product directly from the centered scattering matrix. The common-focal condition makes the regular linear term of an auxiliary spectral potential vanish at every pole. A residue calculation then determines the zeros of the Pfaffian in the variables
\begin{equation}\label{eq:allN-ab}
 \mathfrak a=\frac{\ii k}{2}\bar z,\qquad \mathfrak b=-\frac{\ii k}{2}z .
\end{equation}
The two zeros associated with $m_a$ and $m_a^{-1}$ give one quadratic factor. In Cartesian coordinates, we write
\begin{equation}\label{eq:allN-R}
 R_a=\frac{y^2-x^2}{2}+\frac{u_a}{4}(x^2+y^2).
\end{equation}
Fixing the coordinate-independent normalization by
\begin{equation}\label{eq:allN-leading}
 [\tau_N]_{\mathrm{degree}\,2N}=\prod_{a=1}^N R_a ,
\end{equation}
we obtain
\begin{equation}\label{eq:tau-factorization}
 \tau_N(x,y)=\prod_{a=1}^N\left(R_a+\frac{\ell^2}{16}\Delta_a\right).
\end{equation}
Since $u_a>2$ and $\Delta_a>0$, every factor is strictly positive on the real plane.

The condition \eqref{eq:common-focal-condition} assumes a real focal length $\ell>0$ and hence positive spectral values ${\cal F}_a$. This choice does not exhaust the real integrable configurations. Indeed, simultaneously reversing the signs of all spectral parameters, $m_a\to -m_a$, sends ${\cal F}_a\to -{\cal F}_a$ and, for centered potentials, corresponds to a rotation by $\pi/2$: \begin{equation}
V_{\{-m_a\}}(x,y)=V_{\{m_a\}}(y,-x).
\end{equation}
The resulting potentials remain integrable, with elliptic coordinates whose focal axis is rotated accordingly. In the following, we focus on the regular positive branch $m_a>1$, without loss of the integrable configurations related to it by this rotation.

\subsection{Explicit separation factors}\label{sec:separation}

To see why the focal length in \eqref{eq:common-focal-condition} is shared by all factors, introduce elliptic coordinates
\begin{equation}\label{eq:elliptic-coordinates}
 x=\ell\sinh\xi\sin\eta,\qquad y=\ell\cosh\xi\cos\eta .
\end{equation}
Substituting the elliptic coordinates into a single quadratic factor gives
\begin{equation}\label{eq:allN-RCT}
R_a+\frac{\ell^2}{16}\Delta_a
=
\frac{\ell^2}{16}
(4\cosh^2\xi+u_a-2)
(4\cos^2\eta+u_a-2).
\end{equation}
Thus each Cartesian factor separates into a radial and an angular factor in the same coordinates. Multiplying each factor in \eqref{eq:tau-factorization} by $4m_a$ puts the product into the Cartesian form
\begin{equation}\label{eq:confocal-quadratic}
 \tau_N=C_0\prod_{a=1}^N \left((m_a-1)^2x^2+(m_a+1)^2y^2
 +\frac{\ell^2(m_a^2-1)^2}{4m_a}\right),
\end{equation}
where $C_0$ is independent of $x$ and $y$. Normalizing each factor to have unit constant term gives
\begin{equation}
\label{eq:normalized-factor}
 T_a=1+\alpha_a x^2+\beta_a y^2,
 \qquad
 \alpha_a=\frac{4m_a}{\ell^2(m_a+1)^2},\qquad
 \beta_a=\frac{4m_a}{\ell^2(m_a-1)^2}.
\end{equation}
Thus the same elliptic coordinate system works for all the factors.

For the regular real branch, setting $m_a=e^{q_a}$ gives the parameterization
\begin{equation}
\label{eq:alpha-beta-hyperbolic}
 \alpha_a=\frac{\operatorname{sech}^2(q_a/2)}{\ell^2},
 \qquad
 \beta_a=\frac{\operatorname{csch}^2(q_a/2)}{\ell^2},
\end{equation}
which is useful to see the separation directly. Defining $\zeta_a=\cosh^2(q_a/2)$ and substituting the elliptic coordinates into \eqref{eq:normalized-factor} yields
\begin{equation}
\label{eq:factor-elliptic}
 T_a(\xi,\eta)
 =\frac{(\sinh^2\xi+\zeta_a)(\zeta_a-\sin^2\eta)}{\zeta_a(\zeta_a-1)}.
\end{equation}
Each $T_a$ therefore factorizes into a function of $\xi$ and a function of $\eta$. Since the same elliptic coordinates apply to every factor, the complete $\tau$-function also separates multiplicatively
\begin{equation}
\label{eq:FNGN}
 \tau_N(\xi,\eta)\propto F_N(\xi)G_N(\eta),\qquad
 F_N(\xi)=\prod_{a=1}^{N}(\sinh^2\xi+\zeta_a),\quad
 G_N(\eta)=\prod_{a=1}^{N}(\zeta_a-\sin^2\eta),
\end{equation}
and since the same elliptic coordinates separate every factor, they also separate the potential. Indeed, $V_N=-2\Delta\log\tau_N$, so the logarithm converts the product into a sum of a $\xi$-dependent term and an $\eta$-dependent term. Using \eqref{eq:elliptic-coordinates}, we obtain the St\"ackel form
\begin{equation}
\label{eq:Staeckel-potential}
 V_N(\xi,\eta)=
 \frac{U_N(\xi)+\widetilde U_N(\eta)}{\ell^2(\sinh^2\xi+\sin^2\eta)},
 \qquad
 U_N=-2\frac{d^2}{d\xi^2}\log F_N,
 \quad
 \widetilde U_N=-2\frac{d^2}{d\eta^2}\log G_N.
\end{equation}
The product expressions for $F_N$ and $G_N$ in \eqref{eq:FNGN} give the separated potentials $U_N$ and $\widetilde U_N$ as finite sums of shifted P\"oschl--Teller terms,
\begin{equation}
U_N(\xi)=-2\sum_{a=1}^N\sum_{\pm}\sech^2\!\left(\xi\pm\frac{q_a}{2}\right),\qquad
\widetilde U_N(\eta)=2\sum_{a=1}^N\sum_{\pm}\sec^2\!\left(\eta\pm\frac{\ii q_a}{2}\right).
\label{eq:ptpotentials}
\end{equation}
Notice that $G_N(\eta)=F_N(\ii\eta)$, so that the two separated
potentials are related by analytic continuation,
$\widetilde U_N(\eta)=-U_N(\ii\eta)$.
This relation will be useful in establishing the connection
with the Calogero system in Section~\ref{sec:calogero}.
With $\psi(\xi,\eta)=\Psi(\xi)\widetilde\Psi(\eta)$, the stationary equation $H_N\psi=E\psi$ reduces to
\begin{equation}
\label{eq:elliptic-separated-equations}
\begin{aligned}
 \left[-\partial_\xi^2+U_N(\xi)- E \ell^2\sinh^2\xi\right]\Psi(\xi)
   &=\kappa \Psi(\xi),\\
 \left[-\partial_\eta^2+\widetilde U_N(\eta)-E \ell^2\sin^2\eta\right]\widetilde\Psi(\eta)
   &=-\kappa \widetilde\Psi(\eta),
\end{aligned}
\end{equation}
where $\kappa$ is the separation constant. For $N=0$, the radial and angular equations reduce to the modified and ordinary Mathieu equations, respectively. For a common-focal potential, the periodicity condition $\widetilde\Psi(\eta+2\pi)=\widetilde\Psi(\eta)$ selects a discrete set of values of $\kappa$ at each scattering energy $E$. Each value specifies a radial channel and fixes the eigenvalue of the quadratic integral $Q_N$ in that channel. Separation holds for arbitrary $E$, while the scattering amplitude vanishes at the prescribed energy $E_\ast=k^2$.

\subsection{The quadratic integral of motion}
\label{sec:allN-quadratic-integral}
The preceding separation provides a direct construction of the quadratic conserved operators. Replacing the energy $E$ in \eqref{eq:elliptic-separated-equations} by the full Hamiltonian $H_N=-\Delta+V_N$, acting to the right of the coordinate-dependent factors, we obtain the elliptic-coordinate form of the operators introduced in the one- and two-lump examples,
\begin{equation}
\label{eq:elliptic-integrals}
\begin{aligned}
 H_N^x&=\frac{-\partial_\xi^2+U_N(\xi)}{\ell^2}
 -\sinh^2\xi\,H_N,\\
 H_N^y&=\frac{-\partial_\eta^2+\widetilde U_N(\eta)}{\ell^2}
 +\cos^2\eta\,H_N.
\end{aligned}
\end{equation}
Both operators commute with the Hamiltonian by virtue of its St\"ackel form. Their sum recovers the Hamiltonian, while their difference defines the independent quadratic integral,
\begin{equation}
\label{eq:symmetric-operators}
 H_N=H_N^x+H_N^y,\qquad Q_N=H_N^x-H_N^y,\qquad [H_N,Q_N]=0.
\end{equation}
For a separated eigenstate with energy $E$, the eigenvalue of $Q_N$ is directly related to the separation constant $\kappa$ in \eqref{eq:elliptic-separated-equations},
\begin{equation}
\label{eq:elliptic-Q-eigenvalue}
 Q_N\psi=\left[\frac{2\kappa}{\ell^2}-E\right]\psi.
\end{equation}
The same commuting operators in Cartesian coordinates take the form
\begin{equation}
\label{eq:allN-quadratic-integral}
 H_N^x=p_x^2-\frac{L_z^2+W_N^x(x,y)}{\ell^2},
 \qquad
 H_N^y=p_y^2+\frac{L_z^2+W_N^y(x,y)}{\ell^2}.
\end{equation}
The scalar corrections are additive, just like the potential itself:
$W_N^x=\sum_{a=1}^N w_a^x$ and
$W_N^y=\sum_{a=1}^N w_a^y$.
In terms of the parameters of \eqref{eq:normalized-factor},
the individual contributions are given by
\begin{align}
 w_a^x&=4\alpha_a\ell^2
 \left[1-\frac{x^2}{T_a^2}
 \bigl(3\alpha_a+\beta_a
 +\alpha_a(\alpha_a+\beta_a)x^2
 +\beta_a(3\alpha_a-\beta_a)y^2\bigr)\right],
 \nonumber\\
 w_a^y&=-4\beta_a\ell^2
 \left[1-\frac{y^2}{T_a^2}
 \bigl(\alpha_a+3\beta_a
 +\alpha_a(3\beta_a-\alpha_a)x^2
 +\beta_a(\alpha_a+\beta_a)y^2\bigr)\right].
 \label{eq:scalar-completion}
\end{align}
This expression may be checked directly, but its existence already follows from the separated form of the potential. The same conclusion can be seen from the Bertrand--Darboux compatibility equation, which is linear in $V_N$ and hence allows the scalar completions of the confocal constituents to be added.

Finally, the Bertrand--Darboux analysis in Appendix~\ref{app:BD} shows that, for generic regular common-focal configurations, the second-order commutant is
\begin{equation}
\label{eq:quadratic-commutant}
 \mathcal C_2(H_N)=\operatorname{span}\{1,H_N,Q_N\}.
\end{equation}
This means that any conserved differential operator of order at most two can be expressed as a linear combination of the identity, the Hamiltonian $H_N$, and the additional integral $Q_N$, excluding the existence of further independent quadratic symmetries.
The Hamiltonian therefore possesses a single independent quadratic integral in addition to itself, establishing Liouville integrability. The absence of further independent second-order integrals excludes quadratic superintegrability, although additional higher-order symmetries are not ruled out.
In  Section~\ref{sec:mechanism} we turn to the converse question: why does the existence of  such an integral select the common-focal locus?

\section{Why the common-focal condition is selected}
\label{sec:mechanism}

In Section~\ref{sec:allN-integrability} we established that the common-focal condition \eqref{eq:common-focal-condition} is sufficient for quadratic integrability: it makes the centered Grinevich $\tau$-function factorize and yields a quadratic integral commuting with $H_N$. We now ask whether this tuning is also necessary: does common focality characterize all quadratically integrable potentials within the generic regular family considered here?

We proceed in two steps. First, the two-pairs Pfaffian shows explicitly how a mismatch between the focal parameters obstructs the factorization. We then apply the Bertrand--Darboux compatibility condition to the general potential, thereby testing quadratic integrals without assuming elliptic separation in advance.

\subsection{The obstruction to factorization}

The $\tau$-function of a generic centered Grinevich potential is obtained from a finite-dimensional determinant, or equivalently from the reduced Pfaffian described in Appendix~\ref{app:pfaffian}. Its terms generally mix different reciprocal spectral pairs, so there is no reason for it to be a product of independent quadratic factors.

This obstruction is already visible for $N=2$. Using $u_a$ and $\Delta_a$ from \eqref{eq:udef}
and the quadratic forms $R_a$ from \eqref{eq:allN-R},
the reduced Pfaffian takes the form, up to an overall
coordinate-independent factor,
\begin{equation}
\label{eq:N2pf}
\operatorname{Pf}\Omega
=
\bigl(k^2 R_1+2{\cal F}_1\Delta_1\bigr)
\bigl(k^2 R_2+2{\cal F}_2\Delta_2\bigr)
+4\,\frac{(u_1u_2-4)\Delta_1\Delta_2}{(u_1-u_2)^3}
\,({\cal F}_1-{\cal F}_2).
\end{equation}
Here the ${\cal F}_a$ are exactly the rational functions defined in \eqref{eq:focal-parameters}. Their geometric meaning is particularly transparent in this expression. Comparing the two quadratic factors in the first term with \eqref{eq:tau-factorization}, we see that each would have its own squared focal length $32{\cal F}_a/k^2$ when ${\cal F}_a>0$. The mismatch therefore has two consequences: the factors generally do not share the same foci, and the second term couples the two reciprocal pairs, preventing the Pfaffian from reducing to their product. For distinct, regular spectral pairs on the positive branch the coefficient of ${\cal F}_1-{\cal F}_2$ is nonzero, so this contribution disappears precisely when ${\cal F}_1={\cal F}_2$. When their common value is $k^2\ell^2/32$, the two factors also share the same foci: they become, up to normalization, the confocal quadratics of \eqref{eq:confocal-quadratic}. Detuning the spectral parameters destroys this common-focal structure but leaves fixed-energy invisibility intact.

For arbitrary $N$, the residue argument of Appendix~\ref{app:pfaffian} establishes that common focality is sufficient for the product \eqref{eq:tau-factorization}. However, an obstruction to this particular factorization does not, by itself, exclude quadratic integrability. A different quadratic integral, associated with a different coordinate system, might still exist. To address this possibility, we now consider the compatibility condition for the most general second-order symmetry of the planar Hamiltonian.

\subsection{The converse: the Bertrand--Darboux criterion}

As shown in Appendix~\ref{app:BD}, quadratic integrability requires all constituent centers to coincide, up to an overall translation, for generic regular spectral data. We can therefore restrict the remaining analysis to centered configurations. Centering, up to a translation, follows from the requirement of quadratic integrability rather than being an additional assumption.

We now suppose that a generic regular centered Grinevich Hamiltonian admits a second-order integral $\widetilde Q$, independent of $H_N$. We do not assume the form found in Section~\ref{sec:allN-quadratic-integral}.
We may write such an operator as
\begin{equation}
    \widetilde Q=-\partial_i(K^{ij}\partial_j)+W(x,y),
\end{equation}
where $K^{ij}$ is a symmetric second-order Killing tensor of the Euclidean plane. Since the kinetic parts of $H_N$ and $\widetilde Q$ commute for such a tensor, the first-order derivative terms in $[H_N,\widetilde Q]=0$ yield a relation between $W$ and the potential, together with its compatibility condition:
\begin{equation}
\label{eq:BD-necessity}
\partial_i W=K^{ij}\partial_j V_N,\qquad
\mathrm{d}(K\,\mathrm{d}V_N)=0.
\end{equation}
The first relation fixes the gradient of $W$. Here $\mathrm{d}$ denotes the exterior derivative and $K\,\mathrm{d}V_N$ is the one-form with components $K^{ij}\partial_j V_N$. The second relation, known as the Bertrand--Darboux equation, follows by requiring the mixed derivatives of $W$ to coincide. It thus constrains the potential and the Killing tensor independently of $W$.
The general planar Killing tensor encompasses the Cartesian, polar, parabolic, and elliptic separation possibilities. Thus this test is more general than asking whether the particular elliptic coordinates of \eqref{eq:elliptic-coordinates} still separate a detuned potential.

The calculation is summarized in Appendix~\ref{app:BD}. For generic centered data, reflection parity removes the Killing-tensor components associated with displaced or tilted coordinate systems. After excluding the trivial symmetry given by the Hamiltonian, the remaining possibility is the centered elliptic sector.

The leading large-distance term of the Bertrand--Darboux equation imposes no common-focal restriction. Indeed, at this order the potential is homogeneous of degree $-2$ and is compatible with polar separation by itself. The focal length enters the compatibility equation at the next order, where contributions from the different reciprocal pairs must satisfy individual constraints. Their pole structures are different, so their coefficients must vanish separately.

Writing the parameter of the surviving elliptic Killing tensor as $\ell^2$,
these conditions give
\begin{equation}
\label{eq:BD-forces-focality}
2{\cal F}_a\Delta_a=\frac{k^2 \ell^2}{16}\Delta_a
\qquad\Longrightarrow\qquad
{\cal F}_a=\frac{k^2 \ell^2}{32}\quad (a=1,\ldots,N),
\end{equation}
where we used $\Delta_a\ne0$ on the regular branch and we recover exactly \eqref{eq:common-focal-condition} derived in Section \ref{sec:common-focal-separation}.
Thus, for the generic regular centered potentials on the positive branch $u_a>2$ with distinct $u_a$, the Hamiltonian admits a quadratic integral independent of $H_N$ if and only if ${\cal F}_a=k^2\ell^2/32$ for every $a$ and some $\ell>0$. The same $\ell$ fixes the elliptic coordinates in which the Schr\"odinger equation separates at every energy. The qualification ``quadratic'' matters: higher-order integrals are not tested by the Bertrand--Darboux equation and the possible existence of higher-order integrals outside this locus remains open.

Having established the criterion for quadratic integrability, we are left with a constructive question: given the transparency energy and a prescribed focal length, how should the spectral poles be arranged to satisfy the common-focal condition? In the next section we show that these constraints are precisely the equilibrium conditions of an interacting particle system.

\section{Calogero equilibrium and quadratic integrability}
\label{sec:calogero}

The emergence of integrable many-body systems from nonlinear wave equations is a recurring feature of soliton theory.
A classical example is provided by the rational solutions of the KdV hierarchy, whose poles in the complex spatial plane satisfy the equilibrium equations of the rational Calogero--Moser system \cite{AiraultMcKeanMoser1977}.
This correspondence acquires a dynamical character in the Kadomtsev--Petviashvili (KP) hierarchy, where the motion of the poles with respect to the higher times is governed by the Calogero--Moser hierarchy \cite{Krichever1979,Shiota1994}.
The KdV reduction then recovers the equilibrium constraints by suppressing the dependence on the second KP time.

At the level of the associated linear problem, the Calogero--Moser constraints can be understood as local conditions ensuring the absence of logarithmic terms in the wave functions near the poles of the potential.
Similar conditions arise in the theory of bispectral and algebraically integrable Schr\"odinger operators \cite{DuistermaatGrunbaum1986,ChalykhFeiginVeselov1999}.
A related connection with two-dimensional quantum scattering was established by Novikov, who constructed transparent potentials at fixed energy from trajectories of a lower Calogero--Moser flow \cite{Novikov1992}.

In the present problem, the many-body interpretation emerges in spectral space.
The positions of the spectral poles determine the shape of the invisible potential, while the requirement of an additional quadratic integral constrains their relative positions through the common-focal condition
\eqref{eq:common-focal-condition}.
We show that these constraints admit a mechanical interpretation as the equilibrium conditions of a folded hyperbolic Calogero system in an external confining field.
The reciprocal pairing of the spectral poles gives rise to mirror interactions in logarithmic coordinates, while the common focal length controls the strength of the confinement.

We explore this correspondence from three complementary perspectives. First, we identify the spectral equilibrium and show how the same interaction appears in the separated Schr\"odinger equations, providing a way to identify the transparency energy. We then examine the integrable structure of the auxiliary many-body dynamics. Finally, we study the equilibrium configurations themselves, determining how the spectral parameters vary with the prescribed focal length and obtaining explicit results in two limiting regimes.
Throughout, the auxiliary particle dynamics takes place in spectral space and should not be confused with the physical motion governed by $H_N$.

\subsection{Spectral equilibrium and the auxiliary Calogero system}
It is useful to fix $k$ and prescribe the distance $2\ell$ between the foci. We can then ask how to place the spectral poles to realize this geometry. This reverses the construction of the preceding sections, where the spectral data were given and the foci had to be determined. 
The starting point is the observation that the focal parameters ${\cal F}_a$ are the components of the gradient of a single function of the spectral data. Using the variables $u_a$ introduced in \eqref{eq:udef}, we define the function
\begin{equation}
\label{eq:Phi-u}
 \Phi(u_a)=-\sum_{a=1}^{N}\frac{1}{2(u_a^2-4)}
 +\sum_{a<b}\frac{4-u_au_b}{(u_a-u_b)^2}.
\end{equation}
The first sum involves each reciprocal pair separately, while the second couples distinct pairs. Differentiation with respect to $u_a$ reproduces precisely the rational expression introduced in \eqref{eq:focal-parameters}, namely $\partial\Phi/\partial u_a={\cal F}_a$. Consequently, the common-focal condition \eqref{eq:common-focal-condition} can be interpreted as the stationarity condition of an auxiliary potential energy,
\begin{equation}
\label{eq:critical-u}
 \mathcal U_{\mathrm{Cal}}=-\Phi(u_a)+\frac{k^2\ell^2}{32}\sum_a u_a,
 \qquad
 \frac{\partial\mathcal U_{\mathrm{Cal}}}{\partial u_a}
 =\frac{k^2\ell^2}{32}-{\cal F}_a=0 .
\end{equation}
The overall sign of the function defining the stationarity condition does not affect its stationary points. It is chosen here so that $\mathcal U_{\mathrm{Cal}}$ describes a repulsive interaction in a confining external field, as becomes apparent in the logarithmic spectral coordinates.
To see the mechanical interpretation, we use the parametrization $m_a=e^{q_a}>1$, $u_a=2\cosh q_a$, already introduced in Section~\ref{sec:separation} to describe the factors of the separated potential. Using $u_a^2-4=4\sinh^2 q_a$ and $u_a-u_b=4\sinh((q_a+q_b)/2)\sinh((q_a-q_b)/2)$, the potential energy in \eqref{eq:critical-u} takes the form
\begin{equation}
\label{eq:Calogero-energy}
\mathcal U_{\mathrm{Cal}}
=\frac18\sum_a\csch^2 q_a
+\frac14\sum_{a<b}\left[
\csch^2\!\left(\frac{q_a{-}q_b}{2}\right)
{+}\csch^2\!\left(\frac{q_a{+}q_b}{2}\right)
\right]+\frac{k^2\ell^2}{16}\sum_a\cosh q_a .
\end{equation}
The term depending on $q_a-q_b$ is the standard hyperbolic Calogero interaction, whereas that depending on $q_a+q_b$ describes the interaction with the mirror image of another spectral particle. The first one-body term represents the interaction of each particle with its own mirror at $-q_a$. This is the folded, or $C_N$-type, structure associated with the reciprocal pairing of the original spectral nodes. The last term is a confining external field, with strength controlled by $k\ell$.

Since $\partial u_a/\partial q_a=2\sinh q_a$, the equilibrium equations become
\begin{equation}
\label{eq:critical-q}
\frac{\partial\mathcal U_{\mathrm{Cal}}}{\partial q_a}
=2\sinh q_a\left(\frac{k^2\ell^2}{32}-{\cal F}_a\right)=0,
\qquad a=1,\ldots,N.
\end{equation}
On the regular positive branch $q_a>0$, these conditions are equivalent to common focality. To express the force balance in terms of the individual spectral nodes, we introduce the unfolded system of $2N$ particles with the ordinary hyperbolic Calogero interaction in the same confining field. Treating the coordinates $r_i$ as independent, its potential energy is
\begin{equation}
\label{eq:V-unfolded}
 \mathcal V_{\mathrm{unf}}(r_i)=
 \frac14\sum_{i<j}^{2N}\csch^2\!\left(\frac{r_i{-}r_j}{2}\right)
 +\frac{k^2\ell^2}{16}\sum_i\cosh r_i,\qquad
 \left.\mathcal V_{\mathrm{unf}}\right|_{\rm mirror}=2\mathcal U_{\mathrm{Cal}}.
\end{equation}
On the mirror restriction $r_{2a-1}=q_a$ and $r_{2a}=-q_a$,
the function $\Phi$ introduced in \eqref{eq:Phi-u} takes the form
\begin{equation}
\Phi(u_a)=-\frac18\sum_{i<j}^{2N}
\csch^2\!\left(\frac{r_i-r_j}{2}\right).
\end{equation}
Each interaction between two distinct reciprocal pairs contributes 
four terms to the unfolded sum, while each self-mirror interaction 
contributes one. Thus, the pair interaction in 
$\mathcal V_{\mathrm{unf}}$ is precisely $-2\Phi(u_a)$. The confining field acts on both members of every pair. By varying the $r_i$ independently before imposing the mirror relations, reflection symmetry gives
\[
 \frac{\partial\mathcal U_{\mathrm{Cal}}}{\partial q_a}
 =\left.\frac{\partial\mathcal V_{\mathrm{unf}}}{\partial r_{2a-1}}\right|_{\rm mirror}
 =-\left.\frac{\partial\mathcal V_{\mathrm{unf}}}{\partial r_{2a}}\right|_{\rm mirror}.
\]
Differentiating \eqref{eq:V-unfolded}, the equilibrium conditions \eqref{eq:critical-q} are therefore equivalent to
\begin{equation}
\label{eq:balance-main}
 \sum_{j\ne i}
 \coth\!\left(\frac{r_i-r_j}{2}\right)
 \csch^2\!\left(\frac{r_i-r_j}{2}\right)
 =\frac{k^2\ell^2}{4}\sinh r_i,\qquad i=1,\ldots,2N .
\end{equation}
The repulsion due to the other particles is balanced by the external field. Thus a static equilibrium in spectral space selects precisely the regular centered Grinevich potentials with the prescribed focal length and an independent quadratic integral. As we will show in the last subsection, this equilibrium is a unique minimum up to permutation of the particles.

\subsection{Calogero equilibrium in the separated Schr\"odinger equations}

The equilibrium coordinates $q_a$ determine the shifts $\pm q_a/2$ and $\pm\ii q_a/2$ of the radial and angular P\"oschl--Teller potentials \eqref{eq:ptpotentials}. We now show how these potentials arise from the same Calogero interaction, and how the equilibrium distinguishes the transparency energy within the separated problem.

In the separated equations \eqref{eq:elliptic-separated-equations}, the radial operator contains the terms $-2\sech^2(\xi-r_i/2)$, whose poles in complex $\xi$ are at $\xi=r_i/2+\ii\pi/2$ modulo $\ii\pi$. To use the real spectral coordinates $r_i$ as the actual pole positions, we make the change of variable $r=2\xi+\ii\pi$. Using $\sech^2(z-\ii\pi/2)=-\csch^2 z$ and $\sinh^2\xi=-(\cosh r+1)/2$, the radial operator becomes, up to a constant and with the overall normalization fixed by $\partial_\xi^2=4\partial_r^2$, the complex Schr\"odinger operator
\begin{equation}
\label{eq:complex-separated-operator}
 \mathcal L_E=-\partial_r^2+\mathcal V_E(r),\qquad
 \mathcal V_E(r)=\frac{E\ell^2}{8}\cosh r+
 \frac12\sum_{i=1}^{2N}\csch^2\!\left(\frac{r-r_i}{2}\right).
\end{equation}
Recalling the analytic continuation
$\widetilde U_N(\eta)=-U_N(\ii\eta)$ of the potentials
\eqref{eq:ptpotentials}, we can recover both separated operators
in \eqref{eq:elliptic-separated-equations} from $\mathcal L_E$:
\begin{equation}
\begin{aligned}
\left.4\mathcal L_E\right|_{r=2\xi+\ii\pi}
&=-\partial_\xi^2+U_N(\xi)
-E\ell^2\sinh^2\xi-\frac{E\ell^2}{2},\\
\left.4\mathcal L_E\right|_{r=2\ii\eta+\ii\pi}
&=\partial_\eta^2-\widetilde U_N(\eta)
+E\ell^2\sin^2\eta-\frac{E\ell^2}{2}.
\end{aligned}
\end{equation}
Thus both separated equations are restrictions of the same complex
differential equation, with eigenvalue $\kappa/4-E\ell^2/8$
for $\mathcal L_E$, but sample different contours and obey
different boundary conditions.

Comparing \eqref{eq:complex-separated-operator} with \eqref{eq:V-unfolded}, we see that at $E=E_\ast=k^2$, $\mathcal V_{E_\ast}(r)/2$ is exactly the potential energy of a test particle at $r$ interacting with the $2N$ spectral particles at fixed positions $r_i$ in the same external field. The two P\"oschl--Teller potentials of Section~\ref{sec:separation} thus arise as analytic continuations of the Calogero interaction. While $k^2$ fixes the spectral equilibrium for a given $\ell$, varying the physical scattering energy $E$ leaves the spectral data and the planar potential unchanged; it changes only the coefficient of $\cosh r$ in $\mathcal V_E$.

We can now ask how the equilibrium condition distinguishes the energy $E_\ast$ in the complex equation. Near $r_i$, with $\delta=r-r_i$, the potential in \eqref{eq:complex-separated-operator} has the expansion
\begin{equation}
\label{eq:complex-pole-expansion}
 \mathcal V_E(r)=\frac{2}{\delta^2}+a_i(E)+b_i(E)\delta+O(\delta^2).
\end{equation}
The singular self-interaction is even in $\delta$ and does not contribute to the regular linear coefficient. Since $\mathcal V_{E_\ast}/2$ is the test-particle potential, differentiating its regular part at $r_i$ gives the derivative of the unfolded Calogero energy with respect to $r_i$. At arbitrary $E$, the change in the external field adds a term proportional to $E-E_\ast$:
\begin{equation}
\label{eq:pole-linear-coefficient}
 b_i(E)=2\frac{\partial\mathcal V_{\mathrm{unf}}}{\partial r_i}
 +\frac{(E-E_\ast)\ell^2}{8}\sinh r_i .
\end{equation}
In particular, at the equilibrium configurations selected by \eqref{eq:balance-main},
\begin{equation}
 b_i(E)=\frac{(E-E_\ast)\ell^2}{8}\sinh r_i.
\end{equation}

The local exponents of the Schr\"odinger equation for $\mathcal L_E$ are $-1$ and $2$. For the solution starting with $c_{-1}/\delta$, the coefficient of $\delta^{-2}$ in the equation forces its constant term to vanish. At order $\delta^0$, the terms involving the coefficient of $\delta^2$ cancel between the kinetic and potential terms, so the resonant step of the Frobenius recursion requires $b_i(E)c_{-1}=0$ for the absence of logarithms. The second local solution, with exponent $2$, is regular. Since $r_i\ne0$ on the regular branch, both local solutions are free of logarithms at every pole precisely at $E=E_\ast$, independently of $\kappa$. This is how the Calogero equilibrium distinguishes the transparency energy, even though separation holds at all energies. Invisibility itself follows from the Grinevich construction and holds also away from equilibrium.

The same interaction appears in the operator $\mathcal H_{\rm sp}$ of the factorization proof in Appendix~\ref{app:pfaffian}. In \eqref{eq:app-spectral-H} the contribution of the two opposite-sign poles $h=\pm\sqrt{s_i}$ is $8\lambda^2s_i/(\lambda^2-s_i)^2$. Setting $r=\log\lambda^2$ and $s_i=e^{r_i}$, which are the logarithmic spectral coordinates already used here, and recalling $2\nu=k\ell$, the potential in that operator becomes
\begin{equation}\label{eq:Hsp-potential}
 U(\lambda)=4\mathcal V_{E_\ast}(r)
 =2\nu^2\cosh r+2\sum_{i=1}^{2N}\csch^2\!\left(\frac{r-r_i}{2}\right).
\end{equation}
Since $\lambda\partial_\lambda=2\partial_r$, $\mathcal H_{\rm sp}=4\mathcal L_{E_\ast}$. In the local coordinate $\omega=\log(\lambda/p)=(r-r_i)/2$ around a pole $p^2=s_i$, the regular linear coefficient is consequently
\begin{equation}\label{eq:force-local-pole}
 U_{1,i}=8b_i(E_\ast)=16\frac{\partial\mathcal V_{\rm unf}}{\partial r_i},
\end{equation}
by \eqref{eq:pole-linear-coefficient}. In the original spectral variables, the same coefficient is given by \eqref{eq:res-force}, with $\Lambda_{2a-1}=\Lambda_{2a}=8\mathcal F_a$ as in \eqref{eq:app-LambdaE}. This identity holds also away from equilibrium. In the residue proof, the homogeneous scattering equations require a local simple-pole expansion with no constant term. The action of $\mathcal H_{\rm sp}$ generates a constant term proportional to $U_{1,i}$, which vanishes at equilibrium. Thus the same force balance that ensures logarithm-free local solutions in the separated equations at $E_\ast$ also preserves the local condition needed for common-focal factorization.

\subsection{Integrable auxiliary dynamics}
So far, we have only considered the equilibrium configurations of the
Calogero potential \eqref{eq:Calogero-energy}. We now associate a classical
Hamiltonian dynamics with this potential by introducing canonical momenta
$p_a$ conjugate to the spectral coordinates $q_a=\log m_a$.
In terms of the rescaled canonical variables $\hat q_a=q_a/2$,
$\hat p_a=2p_a$, we have
\begin{equation}
H_{\mathrm{aux}}=\frac12\sum_a p_a^2+\mathcal U_{\mathrm{Cal}}(q_a),
\qquad
4H_{\mathrm{aux}}=\frac12\sum_a\hat p_a^2
+4\mathcal U_{\mathrm{Cal}}(2\hat q_a).
\end{equation}
This Hamiltonian belongs to the hyperbolic $BC_N$ Inozemtsev family
\cite{InozemtsevMeshcheryakov1985,Oshima2007}. In that family the coefficients of $\cosh 2\hat q$ and $\cosh 4\hat q$ can be chosen independently, and here only $\cosh 2\hat q$ is present. The known commuting integrals therefore apply to $H_{\mathrm{aux}}$. There are $N$ independent integrals in involution for the $N$ spectral particles, so their auxiliary dynamics is Liouville integrable \cite{Oshima2007}.
Elliptic members of the Inozemtsev family also arise in the Seiberg--Witten description of supersymmetric gauge theories and in spectral problems associated with scattering equations in AdS \cite{ArgyresChalykhLu2021,EberhardtKomatsuMizera2020}.

The origin of the pair interaction in $H_{\mathrm{aux}}$ can be traced directly to the Cauchy matrix $L$ entering the Grinevich Pfaffian. Its entries are written in terms of the spectral nodes $s_i=e^{r_i}$. We multiply each entry $L_{ij}$ by $\sqrt{s_i s_j}$ to express its dependence on the logarithmic coordinates $r_i$:
\begin{equation}
\sqrt{s_i s_j}\,L_{ij}
=\frac{2\sqrt{s_i s_j}}{s_i-s_j}
=\operatorname{csch}\!\left(\frac{r_i-r_j}{2}\right),
\qquad i\ne j.
\end{equation}
Squaring this kernel yields the pair interaction of the unfolded potential \eqref{eq:V-unfolded}. Using the matrices $S$ and $L$ introduced in
Section~\ref{sec:grinevich}, and defining
$\mathsf C_0=\frac{\ii}{2}S^{1/2}LS^{1/2}$,
the unfolded potential can be written as
\begin{equation}
\mathcal V_{\mathrm{unf}}
=\frac12\operatorname{tr}\mathsf C_0^2
+\frac{k^2\ell^2}{32}\operatorname{tr}(S+S^{-1}).
\end{equation}
This matrix form also provides the building block for a Lax representation of the unfolded Calogero dynamics, directly connecting the scattering data to its conserved quantities.

We introduce momenta $\pi_i$ conjugate to the independent coordinates $r_i$ and define
\begin{equation}
\begin{gathered}
 \mathsf L=\operatorname{diag}(\pi_i)+\mathsf C_0,\qquad
 \mathsf K=\mathsf L^2+\frac{k^2\ell^2}{16}(S+S^{-1}),\\
 H_{\rm unf}=\frac12\sum_i\pi_i^2+\mathcal V_{\mathrm{unf}}=\frac12\operatorname{tr}\mathsf K .
\end{gathered}
\end{equation}
The mirror constraint is preserved by the motion if the momenta are paired as $(p_a,-p_a)$. On this restriction both the symplectic form and the Hamiltonian reduce to twice their folded counterparts, with $H_{\rm unf}\big|_{\rm mirror}=2H_{\rm aux}$.

To see how the confining field enters, we define
\begin{equation}
 \mathsf M_{ij}=\partial_{r_i}(\mathsf C_0)_{ij}\quad(i\ne j),\qquad
 \mathsf M_{ii}=\frac{\ii}{4}\sum_{j\ne i}\csch^2\!\left(\frac{r_i-r_j}{2}\right).
\end{equation}
Writing $\nabla_t Z=\dot Z-[Z,\mathsf M]$, Hamilton's equations give
\begin{equation}
 \nabla_t\mathsf L=-\frac{k^2\ell^2}{32}(S-S^{-1}),\qquad
 \nabla_t S^{\pm1}=\pm\tfrac12\{S^{\pm1},\mathsf L\},
\end{equation}
where the braces denote the anticommutator. 
When computing the evolution of $\mathsf K$, the additional terms cancel, leaving the Lax equation
\begin{equation}
\dot{\mathsf K}=[\mathsf K,\mathsf M].
\end{equation}
Consequently, the traces of powers of $\mathsf K$ are conserved in auxiliary time.
For the planar scattering problem we need only the static configurations of this flow. The physical integral $Q_N$ comes from separation in the plane.

\subsection{Geometry and limiting regimes of the common-focal family}

For a prescribed focal separation, how many distinct sets of spectral data satisfy the equilibrium equations? We may restrict to the ordered chamber $0<q_1<\cdots<q_N$, since relabeling them leaves the potential unchanged. The energy diverges if a particle hits a neighbor, if the first particle reaches its mirror at the origin, or if a particle escapes to infinity. A minimum must therefore lie inside the ordered chamber. The pair potentials are convex functions of their arguments, and the confining field has strictly positive curvature $\frac{k^2\ell^2}{16}\cosh q_a$ in every direction. The energy is strictly convex, so this minimum is the only equilibrium in the chamber. Thus, for every $N$ and every $k\ell>0$, there is a unique set of regular positive common-focal data up to permutation.

We can now characterize the family obtained by varying the focal separation. Writing $c_\ell=k^2\ell^2/32$ and differentiating \eqref{eq:critical-q} at fixed $c_\ell$, we find that the term from differentiating $2\sinh q_a$ vanishes at equilibrium because $\mathcal F_a=c_\ell$. Hence the Hessian of the Calogero energy satisfies
\begin{equation}
G_{ab}=\left.\frac{\partial^2\mathcal U_{\rm Cal}}{\partial q_a\partial q_b}\right|_{\rm eq}
=-2\sinh q_a\left.\frac{\partial\mathcal F_a}{\partial q_b}\right|_{\rm eq}.
\end{equation}
Since $G$ is positive definite and $q_a>0$, the Jacobian of the focal parameters is invertible. Requiring their values to coincide, without prescribing the common value, therefore imposes $N-1$ independent conditions on the $N$ spectral coordinates. Together with the uniqueness of the equilibrium for each $\ell$, this shows that at fixed $k$ the ordered common-focal data form a smooth one-parameter family parametrized by $\ell>0$.

To see how the spectral coordinates move along this family, we differentiate $\mathcal F_a(q)=c_\ell$ with respect to $c_\ell$ and use the preceding identity:
\begin{equation}
\sum_b G_{ab}\frac{dq_b}{dc_\ell}=-2\sinh q_a.
\end{equation}
The signs of the entries of $G$ determine the direction of this response. For the interaction $f(x)=\tfrac14\csch^2(x/2)$, the function $f''=f+6f^2$ is even and decreases on the positive half-line. Hence $G_{ab}=f''(q_a+q_b)-f''(q_a-q_b)<0$ for $a\ne b$. Every row sum of $G$ is positive: the difference interactions cancel in the sum, while the remaining terms have positive curvature. If $v_a=dq_a/dc_\ell$ were a non-negative maximum among the components of $v$, then $(Gv)_a\ge v_a\sum_bG_{ab}\ge0$, contradicting the right-hand side of the equation above. Thus $dq_a/dc_\ell<0$ for every $a$. Increasing the focal separation moves every positive spectral coordinate towards its mirror.

Although the equilibrium is unique, its positions are generally determined by coupled nonlinear equations. We now examine the strong- and weak-confinement limits, where these positions can be found analytically. To this end, it is convenient to return to the unfolded potential \eqref{eq:V-unfolded}, whose restriction to the mirror locus is $2\mathcal U_{\rm Cal}$. In this description all $2N$ particles interact through their differences, and the two asymptotic regimes amount to different limits of the same pair interaction and confining field.

For $k\ell\gg1$, the particles approach the origin. The repulsion becomes inverse-square and the confining field becomes harmonic. Balancing these terms, $r^{-2}\sim k^2\ell^2 r^2$, gives the scale $r\sim(k\ell)^{-1/2}$. In the rescaled coordinates $\mu_i=\sqrt{k\ell/4}\,r_i$, dividing $\mathcal V_{\rm unf}$ by $k\ell/4$ and dropping additive constants leaves the ordinary rational Calogero potential for $2N$ particles in a harmonic trap,
\[
\sum_{i<j}^{2N}\frac{1}{(\mu_i-\mu_j)^2}+\frac12\sum_i\mu_i^2.
\]
Up to an additive constant this potential is $\frac12|\nabla_\mu\mathcal G|^2$, where
\begin{equation}
\mathcal G=\frac12\sum_i\mu_i^2-\sum_{i<j}\log|\mu_i-\mu_j|.
\end{equation}
The function $\mathcal G$ is strictly convex in the ordered chamber and diverges at its boundaries and at infinity. Its unique critical point therefore minimizes the rational potential. The corresponding equilibrium equations are
\begin{equation}
\mu_i=\sum_{j\ne i}\frac{1}{\mu_i-\mu_j},
\qquad i=1,\ldots,2N.
\end{equation}
These are the equations for the zeros of the Hermite polynomial $H_{2N}(\mu)$: the polynomial with these zeros satisfies $P''-2\mu P'+4NP=0$. The equilibrium of the unfolded system is symmetric under reflection, consistently with the mirror relations $r_{2a-1}=q_a$, $r_{2a}=-q_a$. Since $H_{2N}(\mu)=(-1)^N2^{2N}N!L_N^{(-1/2)}(\mu^2)$, its positive roots are $\sqrt{t_a}$, where the $t_a$ are the zeros of $L_N^{(-1/2)}(t)$ \cite{CalogeroEquilibrium1977,OdakeSasaki2002}. Equivalently, the equations for the squared positive positions are $2\sum_{b\ne a}(t_a-t_b)^{-1}+1/(2t_a)=1$. Thus the appearance of Laguerre polynomials in the folded system follows directly from the pairing of the Hermite roots, and the leading positions are $q_a\simeq\sqrt{4t_a/(k\ell)}$.

The first position-dependent correction to the rescaled potential is $(4/k\ell)\sum_i\mu_i^4/24$, from the quartic term of the confining field; the pair interactions contribute only additive constants at this order. Writing $\mu_i=\mu_i^{(0)}+(4/k\ell)\delta\mu_i+O((k\ell)^{-2})$, with $\mu_i^{(0)}$ a Hermite root, the linearized equilibrium condition is $G_{\rm rat}\delta\mu=-(\mu^{(0)})^3/6$, where $G_{\rm rat}$ is the Hessian of the rational potential at equilibrium and powers of vectors are componentwise. At the critical point of $\mathcal G$, $G_{\rm rat}=(\operatorname{Hess}\mathcal G)^2$. The Hermite-root equations allow the linear response to be solved within the span of $\mu^{(0)}$ and $(\mu^{(0)})^3$. Retaining the positive roots yields
\begin{equation}
q_a=\sqrt{\frac{4t_a}{k\ell}}
\left[
1-\frac{4}{k\ell}\left(\frac{t_a}{96}+\frac{4N-3}{64}\right)
+O\left(k^{-2}\ell^{-2}\right)
\right].
\end{equation}
Thus the spectral data in the strong-confinement regime are determined by the zeros of classical orthogonal polynomials, with the correction above quantifying their departure from the rational Calogero limit.

Hermite polynomials and their Wronskians also appear in the characterization of monodromy-free Schr\"odinger operators with quadratic growth \cite{Oblomkov1999} and in the asymptotic analysis of potentials associated with the ODE/IM correspondence \cite{ContiMasoero2021}.

In the opposite regime of weak confinement, the particles spread apart and the pair interactions decay exponentially. For the following discussion we temporarily order the unfolded coordinates as $(r_1,\ldots,r_{2N})=(-q_N,\ldots,-q_1,q_1,\ldots,q_N)$. Only the nearest-neighbor interactions and the confining field at the two ends contribute at leading order,
\begin{equation}
\mathcal V_{\rm unf}\simeq\sum_{i=1}^{2N-1}e^{r_i-r_{i+1}}
+c_\ell\left(e^{-r_1}+e^{r_{2N}}\right).
\end{equation}
This is a chain of exponential repulsions confined at both ends. The balance of the forces on every interior particle gives $e^{r_{i-1}-r_i}=e^{r_i-r_{i+1}}$: all neighboring particles have the same leading separation $d$. Reflection symmetry then gives $q_a\simeq(a-\frac12)d$. The force balance on the last particle, $e^{-d}\simeq c_\ell e^{(N-1/2)d}$, determines the common scale,
\begin{equation}
\varepsilon=\left(\frac{k^2\ell^2}{32}\right)^{2/(2N+1)},\qquad
d\simeq\log\frac1\varepsilon .
\end{equation}

The first correction changes the common separation but preserves the equispacing to this order. For $N\ge2$, the first correction to the nearest-neighbor force contributes $4e^{-2d}$ at the outermost particle, and the second neighbor adds $e^{-2d}$. In the interior the corrections cancel, with the missing second-neighbor force at each penultimate particle compensated by the confining field. The leading exponential potential is strictly convex in the displacements (all neighboring differences and both endpoints are constrained), so this linear response is unique. The corrected endpoint balance is therefore
\[
 e^{-d}+5e^{-2d}=c_\ell e^{(N-1/2)d}+O(\varepsilon^3).
\]
It gives $d=\log(1/\varepsilon)+10\varepsilon/(2N+1)+O(\varepsilon^2)$. For $N=1$ the subleading confining force $-c_\ell e^{-d/2}$ compensates for the absent second neighbor, giving the same correction. Hence
\begin{equation}
q_a=\left(a-\frac12\right)\log\frac1\varepsilon
+\frac{5(2a-1)}{2N+1}\,\varepsilon+O\left(\varepsilon^2\right).
\end{equation}
In particular, the unfolded coordinates are approximately equidistant at weak confinement, so the original Grinevich parameters $m_a=e^{q_a}$ are approximately geometrically spaced.

The Laguerre construction does not extend directly to finite $k\ell$ by the same square completion. Indeed, in the folded logarithmic ansatz $\mathcal G=\sum_a\mathcal J(u_a)-\sum_{a<b}\log|u_a-u_b|$, the cross term in $\tfrac12|\nabla_q\mathcal G|^2$ is proportional to $[h(u_a)-h(u_b)]/(u_a-u_b)$, where $h(u)=(u^2-4)\mathcal J'(u)$. For $N\ge2$, preserving the pair interaction requires $h$ to be at most quadratic: a quadratic $h$ generates an additional $\cosh 2q$ term, whereas a linear $h$ gives no growing confining field. The pure $\cosh q$ field is thus not obtained by this particular construction, although other exact descriptions are not excluded. Related discrete quantum states and polynomial constructions were studied in \cite{InozemtsevMeshcheryakov1986,Inozemtsev2011}.

\bigskip

The specific mechanism here is that a folded Calogero equilibrium provides a spectral criterion for a hidden, energy-independent symmetry of a stationary two-dimensional scatterer. It suggests a possible way to search for similarly distinguished sectors in other inverse-scattering constructions.

\section{Discussion and outlook}

In this work we have established a connection between fixed-energy quantum invisibility, hidden symmetries of two-dimensional Schr\"odinger operators and equilibria of integrable many-body systems. Starting from the Grinevich potentials associated with the Novikov--Veselov hierarchy, which are invisible at a prescribed positive energy $E_\ast=k^2$ for every incident and outgoing direction, we have shown that a classical equilibrium in the space of spectral data selects the configurations that admit an independent quadratic integral $Q_N$ at arbitrary energy.

For $N\geq2$, this additional conservation law is not generic.
For arbitrary $N$, we have determined which spectral data give rise to this additional conservation law in the centered real family. On the regular positive branch with distinct $u_a>2$, each spectral quartet determines a focal parameter $\mathcal F_a$. Common focality requires all $N$ parameters to coincide.
On this locus the $\tau$-function factorizes into $N$ quadratic factors sharing a single pair of foci, and the stationary Schr\"odinger equation separates exactly in elliptic coordinates. The Bertrand--Darboux analysis establishes the converse for generic data by testing all planar second-order symmetries, without assuming elliptic separation.Within this class of symmetries, $Q_N$ is unique for generic common-focal data, up to normalization and addition of multiples of the Hamiltonian and the identity.

The common-focal equations are precisely the equilibrium equations of a folded hyperbolic Calogero system in an external $\cosh q$ field.
This auxiliary system belongs to the integrable hyperbolic $BC_N$ Inozemtsev family. The known connection between soliton poles and Calogero--Moser dynamics \cite{AiraultMcKeanMoser1977,Novikov1992} thus takes a different form here: the static equilibrium in spectral space determines a hidden symmetry of the planar quantum Hamiltonian.
This provides a constructive answer to the inverse problem. Once the transparency energy and the focal separation $2\ell$ are prescribed, the unique minimum of the auxiliary energy fixes all $N$ spectral coordinates up to permutation. Thus, at fixed $N$ and $k$, varying $\ell$ generates the entire ordered common-focal family.
The many-body description also gives analytic information about this family: in the strong-confinement limit the folded positions are determined, to leading order, by Laguerre zeros, whereas at weak confinement the Grinevich parameters become approximately geometrically spaced.

Under the assumptions stated above, we obtain
\begin{equation}
\label{eq:Calogero-integrability-summary}
\text{folded Calogero equilibrium}
\;\Longleftrightarrow\;
\text{common focality}
\;\Longleftrightarrow\;
\text{quadratic integrability},
\end{equation}
The existence of higher-order symmetries elsewhere in the Grinevich family remains open.

How does the transparency energy enter a problem that separates at every energy? The radial and angular equations are restrictions of a single differential equation in a complex variable.
At $E=E_\ast$, the complex operator and the spectral operator used in the proof of the Pfaffian factorization are related by the exact identity $\mathcal H_{\rm sp}=4\mathcal L_{E_\ast}$.
At the Calogero equilibrium, both local solutions are free of logarithmic terms at every pole precisely at $E=E_\ast$, independently of the separation constant.
The same force balance that ensures the factorization of the $\tau$-function and selects the geometry of separation thus distinguishes the transparency energy within the separated problem. While invisibility itself follows from the original Grinevich construction, this analytic characterization explains how the special energy reappears in a problem that separates at arbitrary energy.

The resulting potentials provide explicit examples of real, regular and spatially decaying quantum systems with a genuine two-dimensional scattering continuum and an independent quadratic integral. The coexistence of these properties makes it possible to investigate the interplay between invisibility and integrability beyond the familiar one-dimensional reflectionless systems.

At $E_\ast$, the scattering amplitude vanishes although the wave function remains distorted in the vicinity of the potential.
Since the problem separates, the probability density, phase and current can be analyzed through one-dimensional ordinary differential equations. These observables may provide a particularly clear illustration of how nontrivial internal quantum dynamics can coexist with complete far-field invisibility.
The relation between the two separated equations and their common complex continuation also offers a starting point for studying the scattering problem at energies other than $E_\ast$.

A second direction is controlled detuning. For a fixed common-focal potential, the quadratic integral is conserved at every incident energy, so one can study how the scattering amplitude departs from its exact zero at $E_\ast$ while preserving integrability. Conversely, varying the spectral data at fixed $E_\ast$ preserves invisibility throughout the family considered here, while for $N\geq2$ a displacement away from the common-focal locus generically removes the independent quadratic integral.
These two types of deformation offer a way to disentangle the effects of quantum invisibility and stationary integrability on scattering observables.

It would also be interesting to explore whether analogues of the coupling- and particle-number intertwiners known for quantum Calogero models \cite{CorreaLechtenfeldPlyushchay2014,CarrilloMoralesCorreaLechtenfeld2021,CorreaInzunzaLechtenfeld2025} exist within the common-focal family.

A further natural direction is to extend our construction beyond real Grinevich potentials to complex, non-Hermitian systems. Of particular interest are parity-time $\mathcal{PT}$-symmetric potentials satisfying $V(x,y)=V^*(-x,-y)$, which may retain real spectral properties despite their non-Hermiticity \cite{BenderBoettcher1998}. It would be interesting to investigate whether suitable complex spectral data admit analogous Pfaffian factorizations and separation of variables, and whether fixed-energy invisibility can coexist with quadratic integrability and unbroken $\mathcal{PT}$ symmetry.

More broadly, our results show how a classical equilibrium of spectral data can select an energy-independent quantum conservation law in a fixed-energy inverse-scattering construction. Whether similar equilibrium criteria identify distinguished sectors with hidden symmetries in other integrable hierarchies and scattering problems is a natural question raised by this work.

\section*{Acknowledgements}

M.S.B. acknowledges support from the Fondo Nacional de Desarrollo Científico y Tecnológico (FONDECYT) through Exploración grant No. 13250014.
D.B. acknowledges support from a UKRI Future Leaders Fellowship Renewal (grant number UKRI2067) and a Young Scientist Training (YST) Fellowship from the Asia Pacific Center for Theoretical Physics (APCTP). D.B. also thanks Universidad de Santiago de Chile (USACH) for the support and hospitality during a visit were this work was initiated, as well as Universidad Arturo Prat (UNAP) for the support and hospitality and APCTP for the partial support, to attend the \textit{2nd Chile-Korea Workshop} held in Santiago de Chile on 28-31 July 2026. 
F.C. acknowledges support from FONDECYT grants Nos. 1252036 and 13250014, and from the Universidad de Santiago de Chile (USACH) project 042531CS\_Ayudante. M.S.B., D.B. and F.C. thank the Instituto de Sistemas Complejos de
Valparaíso (ISCV) for its hospitality during a visit in which part
of this work was carried out.
L.I. acknowledges support from USACH project 042531CS\_Ayudante and by ANID -- Subdirección de Capital Humano/Postdoctorado Becas Chile/2025 -- 74250048. The supplementary Lean~4 formalizations were AI-generated, without manual modifications to the code.

\vfill\newpage

\appendix

\section{Factorization of the centered Grinevich Pfaffian}
\label{app:pfaffian}

The main result of Section~\ref{sec:allN-integrability} relies on a rather special property of the centered Grinevich potentials: when all spectral pairs have the same focal parameter, the Pfaffian defining the potential becomes a product of simple quadratic factors. This is not evident from the original scattering matrix, whose off-diagonal entries couple different spectral poles. Here we explain why the common-focal condition removes this obstruction.

The factorization can be approached directly through algebraic manipulations of the Pfaffian, although the required cancellations become rather cumbersome for general $N$. Here we adopt an alternative proof based on the motion of its zeros, which makes the role of the common-focal condition more transparent.

We temporarily regard the two variables $\mathfrak a$ and $\mathfrak b$ introduced in \eqref{eq:allN-ab} as independent. At large $\mathfrak b$, each reduced spectral node determines one zero of the Pfaffian, with a known asymptotic slope. We will show that the common-focal condition fixes how these zeros move at finite $\mathfrak b$, and that the two zeros belonging to each reciprocal pair combine into a quadratic factor.

For distinct centered spectral parameters $m_a>1$, we assume $\mathcal F_a=\nu^2/8$ for every $a$, with $\nu>0$ and $\Delta_a$ defined in \eqref{eq:udef}. Our aim is to establish
\begin{equation}\label{eq:app-factorization}
 T(\mathfrak a,\mathfrak b):=(-1)^N\operatorname{Pf}\Omega
 =\prod_{a=1}^N\left[
 (\mathfrak a+\mathfrak b/m_a)(\mathfrak a+m_a\mathfrak b)
 +\frac{\nu^2}{4}\Delta_a\right].
\end{equation}
Once the independent variables are returned to their physical values, this identity gives the factorization of the $\tau$-function used to establish elliptic separation in the main text.

\subsection{From the scattering determinant to a polynomial}

We start from the original $4N$ spectral poles \eqref{eq:quartets-pairs}, but organize them into the $2N$ opposite-sign doublets associated with the reduced nodes,
\begin{equation}
 s_{2a-1}=m_a,\qquad s_{2a}=m_a^{-1},\qquad
 p=\pm\sqrt{s_i}.
\end{equation}
In the original scattering matrix $A$ of \eqref{vfroma}, the centered choice corresponds to $\gamma_p=\frac{1}{2p}$. With $\mathfrak a$ and $\mathfrak b$ treated as independent, its entries are
\begin{equation}
 A_{pp}=\mathfrak a+\frac{\mathfrak b}{p^2}+\frac{1}{2p},
 \qquad A_{ph}=\frac{1}{h-p}\quad(h\ne p).
\end{equation}
The physical specialization is $\mathfrak a=\ii k\bar z/2$ and $\mathfrak b=-\ii kz/2$, up to the reflection $y\mapsto-y$.
We return to this harmless difference of convention at the end.

The first step is to eliminate the redundant sign labels $p$ and $-p$.
We define $t_i=\sqrt{s_i}$ and express an input vector $X$ in terms of its even and odd components within each doublet,
\begin{equation}
U_{i}=\frac{(X_{t_i}+X_{-t_i})}{2} \,\, ,
\qquad 
V_{i}=\frac{(X_{t_i}-X_{-t_i})}{2t_i}\,\, ,
\qquad \text{such that} \qquad
X_{\pm t_i}=U_i\pm t_i V_i \,\, .
\end{equation}
We define similar even and odd combinations of an output vector $Y=AX$ and then order the even components before the odd ones. In this basis the matrix takes the block form
\begin{equation}\label{eq:app-even-odd}
 A'=\begin{pmatrix}D&\Theta+ee^t\\-L&D\end{pmatrix},
 \qquad e=(1,\ldots,1)^t,
\end{equation}
where
\begin{equation}
\begin{aligned}
S &= \operatorname{diag}(s_i),
\qquad \qquad \quad \quad \,\,\,
D = \mathfrak a I+\mathfrak b S^{-1},\\[4pt]
L_{ij} &=
\begin{cases}
\dfrac{2}{s_i-s_j}, & i\ne j,\\[4pt]
0, & i=j,
\end{cases}
\qquad
\Theta=-\frac12(SL+LS).
\end{aligned}
\end{equation}
The transformations of the input and output vectors have compensating determinants, so $\det A'=\det A$. The only term in \eqref{eq:app-even-odd} that is not part of the skew-symmetric Pfaffian matrix is the rank-one contribution $ee^t$.
For example, when $i\ne j$ the even--odd matrix element is $\frac{2s_j}{s_j-s_i}=(\Theta)_{ij}+1$, while the same-doublet contribution is precisely $1$.

We now multiply $A'$ on the left by $\left(\begin{smallmatrix}0&-I\\ I&0\end{smallmatrix}\right)$.
The result can be written as $B+gg^t$, where
\begin{equation}
 B=\begin{pmatrix}L&-D\\D&\Theta\end{pmatrix},
 \qquad g=\binom{0}{e}.
\end{equation}
The matrix $B$ is skew-symmetric and has even order. Its adjugate is therefore skew-symmetric as well, implying $g^t\operatorname{adj}(B)g=0$. The determinant formula for a rank-one update then gives $\det(B+gg^t)=\det B$: the extra term does not contribute. After reversing the signs of the lower block of rows and columns, we recover the matrix $\Omega$ of Section~\ref{sec:grinevich}
\begin{equation}
\begin{pmatrix}
I & 0
\\
0 & -I
\end{pmatrix}
(B+gg^{t})
\begin{pmatrix}
I & 0
\\
0 & -I
\end{pmatrix}=\Omega+gg^{t} \,\, ,
\qquad \qquad 
\Omega=\begin{pmatrix}L&D\\-D&\Theta\end{pmatrix} \,\, ,
\end{equation}
and obtain
\begin{equation}\label{eq:app-det-pfaffian}
 \det A=T^2.
\end{equation}
This reduction is useful because we can now work with a polynomial of degree $2N$, rather than with the determinant of a $4N\times4N$ matrix.

To locate its zeros, we first examine the highest-degree terms in $\mathfrak a$ and $\mathfrak b$. The Pfaffian term containing all $2N$ entries of $D$ has sign
$(-1)^{(2N)(2N-1)/2}=(-1)^N$. Hence the signed
Pfaffian $T$ in \eqref{eq:app-factorization} has leading part
\begin{equation}\label{eq:app-leading}
 T(\mathfrak a,\mathfrak b)
 =\prod_{i=1}^{2N}\left(\mathfrak a+\frac{\mathfrak b}{s_i}\right)
 +\text{terms of total degree at most }2N-2.
\end{equation}
The absence of terms of degree $2N-1$ follows directly from the Pfaffian matching: if one entry of $D$ is omitted, at least one more must be omitted so that the unused indices can be paired within the two diagonal blocks.

We set $\mathfrak a=\mathfrak b R$ and divide by $\mathfrak b^{2N}$. At large $\mathfrak b$ we find
\begin{equation}
 \mathfrak b^{-2N}T(\mathfrak b R,\mathfrak b)
 =\prod_{i=1}^{2N}\left(R+\frac1{s_i}\right)
 +O(\mathfrak b^{-2}).
\end{equation}
Since the reduced nodes are distinct, the limiting roots are simple. 
They therefore continue to $2N$ local branches of zeros with
\begin{equation}\label{eq:app-root-asymptote}
 \mathfrak a(\mathfrak b)
 =-\frac{\mathfrak b}{s_i}+O(\mathfrak b^{-1}).
\end{equation}
Thus every reduced node fixes one asymptotic direction of a zero curve.
The remaining task is to determine these curves away from infinity.

\subsection{Why common focality controls the spectral poles}

We now follow one of the zero branches of $T$. On this branch $\det A=0$, so the scattering matrix has a nonzero null vector $Av=0$. At large $\mathfrak b$ we may choose $v$ meromorphically along the branch. The components $v_p$ define a rational function of the spectral parameter, and we dress it with the same exponential factor that appears in the scattering problem:
\begin{equation}\label{eq:app-aux-wave}
 \varrho(\lambda)=\sum_p\frac{v_p}{\lambda-p},\qquad
 \psi(\lambda)=e^{f(\lambda)}\varrho(\lambda),\qquad
 f(\lambda)=-\mathfrak a\lambda+\frac{\mathfrak b}{\lambda}.
\end{equation}
Here $\varrho$ has the pole structure of the dressing factor $\chi_\lambda$ in Section~\ref{sec:grinevich}, but its residues now solve the homogeneous equation $Av=0$. The exponent reproduces the free-wave phase after the physical specialization of $\mathfrak a,\mathfrak b$. We use $\psi$ to study the zeros of the determinant.

We can establish one useful property of this auxiliary function as follows. We express the null vector in the original pole basis as $v_{\pm t_i}=U_i\pm t_iV_i$ and collect its even and odd components into $\widehat v=\binom{U}{V}$. The matrix reduction above turns $Av=0$ into
\begin{equation}\label{eq:app-kernel-folded}
 (B+gg^t)\widehat v=0,\qquad g=\binom{0}{e}.
\end{equation}
The important point is that $B$ is skew-symmetric. Multiplying the kernel equation by $\widehat v^t$ therefore gives
\begin{equation}\label{eq:app-kernel-identity}
 0=\widehat v^t(B+gg^t)\widehat v
  =(g^t\widehat v)^2=\left(\sum_{i=1}^{2N}V_i\right)^2.
\end{equation}
Consequently, the odd components of $\hat{v}$ sum to zero. In terms of the rational function introduced above, this means
\begin{equation}\label{eq:app-rho-origin}
 \varrho(0)=-\sum_p\frac{v_p}{p}
 =-2\sum_{i=1}^{2N}V_i=0.
\end{equation}
Thus $\varrho$ has a zero at the origin on every branch of the scattering determinant, because of its skew-symmetric matrix structure.

The null-vector equation imposes an especially useful condition at every pole: the $p$-th row of $Av=0$ fixes the regular part of $\varrho$ at $p$ to be $A_{pp}v_p$. Introducing the local logarithmic coordinate $\omega=\log(\lambda/p)$, so that $\lambda=p$ corresponds to $\omega=0$, and using
\begin{equation}
 \frac{1}{\lambda-p}
 =\frac1p\left(\frac1\omega-\frac12+O(\omega)\right),
 \qquad
 \left.\frac{\partial f}{\partial\omega}\right|_{\omega=0}
 =-\mathfrak a p-\frac{\mathfrak b}{p},
\end{equation}
we then see that multiplication by $e^f$ cancels the regular term $A_{pp}v_{p}$ from $\varrho$ in the local expansion around $\lambda=p$. Thus the dressed function has the form
\begin{equation}\label{res:local}
 \psi(\lambda)
 =\frac{c_{-1}}{\omega}+c_1\omega+c_2\omega^2
 +O(\omega^3).
\end{equation}
The missing $\omega^0$ term is the key property: it will allow us to construct rational products without residues at any of the original spectral poles.

We next ask whether this local structure is preserved by a second operator. We consider the one-dimensional Schr\"odinger operator acting in the spectral coordinate $\log\lambda$,
\begin{equation}\label{eq:app-spectral-H}
 \mathcal H_{\rm sp}=-\partial^2+U(\lambda),\qquad
 \partial=\lambda\partial_\lambda,\qquad
 U(\lambda)=\nu^2\left(\lambda^2+\frac{1}{\lambda^{2}}\right)
 +2\sum_h\frac{\lambda h}{(\lambda-h)^2}.
\end{equation}
This is not the physical two-dimensional Hamiltonian. It is the spectral-space operator associated with the Calogero test-particle potential \eqref{eq:Hsp-potential}, discussed in Section~\ref{sec:calogero}. Its role in the proof is to translate the common-focal condition into a local statement at the poles.

Near $\lambda=p$, the self-interaction term in $U$ is $\frac{2e^\omega}{(e^\omega-1)^2}=\frac{2}{\omega^2}-\frac16+O(\omega^2)$.
We write the full expansion as
\begin{equation}
 U=\frac{2}{\omega^2}+U_0+U_1\omega+O(\omega^2).
\end{equation}
When $\mathcal H_{\rm sp}$ acts on \eqref{res:local}, the apparent third-order pole cancels between the kinetic and potential terms.
The contributions involving $c_2$ also cancel in the constant term and what remains at $\omega^0$ is simply $U_1c_{-1}$. Therefore $\mathcal H_{\rm sp}\psi$ has the same absence of a constant term as $\psi$, provided $U_1=0$ at every pole.

We can evaluate this condition directly from \eqref{eq:app-spectral-H} using $\omega=\log{(\lambda/p)}$ around $\omega=0$. The self-interaction term in the sum does not contribute, while the other terms give a linear coefficient
\begin{equation}\label{eq:app-U1-poles}
 U_1=2\nu^2\left(p^2-\frac{1}{p^{2}}\right)
 -2\sum_{h\ne p}\frac{ph(p+h)}{(p-h)^3}.
\end{equation}
TThe contribution from $h=-p$ vanishes, while those associated
with another reduced node, $h=+t_l$ and $h=-t_l$, combine into
\begin{equation}\label{eq:app-pole-doublet}
 pt_l\left[
 \frac{p+t_l}{(p-t_l)^3}-\frac{p-t_l}{(p+t_l)^3}
 \right]
 =\frac{8s_i s_l(s_i+s_l)}{(s_i-s_l)^3},
\end{equation}
where we have used $p^2=s_i$ and $t_l^2=s_l$.
Consequently, we can write
\begin{equation}\label{eq:app-U1-nodes}
\begin{aligned}
U_{1,i}
={}&2\nu^2\left(s_i-\frac{1}{s_i}\right)
-16s_i\sum_{l\ne i}\frac{s_l(s_i+s_l)}{(s_i-s_l)^3}\\
={}&2\left(s_i-\frac{1}{s_i}\right)
\left[\nu^2-\frac{8s_i^2}{s_i^2-1}
\sum_{l\ne i}\frac{s_l(s_i+s_l)}{(s_i-s_l)^3}\right].
\end{aligned}
\end{equation}
To relate this expression to the focal parameters, we regroup
the contributions into complete reciprocal pairs.
For $s_i=m_a$, we distinguish the node $m_a^{-1}$ in the same
pair from the two nodes $m_b,m_b^{-1}$ in each other pair.
Recalling that $u_a=m_a+m_a^{-1}$ and $\Delta_a=u_a^2-4$,
and using $u_a-u_b=(m_a-m_b)(1-1/(m_am_b))$, we obtain
\begin{align}
 \frac{m_a^2}{m_a^2-1}
 \frac{m_a^{-1}(m_a+m_a^{-1})}{(m_a-m_a^{-1})^3}
 &=\frac{u_a}{(u_a^2-4)^2},\nonumber\\
 \frac{m_a^2}{m_a^2-1}
 \sum_{b\ne a}\sum_{s\in\{m_b,m_b^{-1}\}}
 \frac{s(m_a+s)}{(m_a-s)^3}
 &=\sum_{b\ne a}\frac{u_a u_b+u_b^2-8}{(u_a-u_b)^3}.
 \label{eq:app-reciprocal-identities}
\end{align}
These two terms are precisely the single-pair and pair-interaction contributions to \eqref{eq:focal-parameters}, the focal function $\mathcal F_a$ introduced in Section~\ref{sec:allN-integrability}. Because their expressions are invariant under $m_a\mapsto m_a^{-1}$, both nodes in a reciprocal pair give the same result. More explicitly, we define
\begin{equation}\label{eq:app-LambdaE}
 \Lambda_i=\frac{8s_i^2}{s_i^2-1}
 \sum_{l\ne i}\frac{s_l(s_i+s_l)}{(s_i-s_l)^3},
 \qquad
 \Lambda_{2a-1}=\Lambda_{2a}=8\mathcal F_a \,\, ,
\end{equation}
which allows to rewrite the above local coefficient as
\begin{equation}\label{eq:res-force}
 U_{1,i}=2\left(s_i-\frac{1}{s_i}\right)(\nu^2-\Lambda_i).
\end{equation}
This is the decisive step. Under the common-focal condition $8\mathcal F_a=\nu^2$, the coefficient $U_{1,i}$ vanishes at every pole. Thus, $\mathcal H_{\rm sp}\psi$ has the same local form \eqref{res:local} as $\psi$ itself. The equilibrium condition in spectral space has become a precise cancellation condition for the auxiliary wave function.

\subsection{From local cancellations to the motion of a zero}

We now turn this local information into an equation for a zero $\mathfrak a(\mathfrak b)$ of the Pfaffian. The idea is to form products of auxiliary functions $\psi$ at opposite spectral parameters. Because $f(-\lambda)=-f(\lambda)$, their exponential factors cancel, leaving rational functions. Moreover, if both factors have the pole behavior \eqref{res:local}, their product has no simple-pole term in the coordinate $\omega=\log(\lambda/p)$. Indeed, reflection $\lambda\mapsto-\lambda$ maps the pole $p$ to $-p$ without changing this local coordinate.

For such a product $P(\lambda)$ we may apply the residue theorem to $P(\lambda)\,d\lambda/\lambda$. All residues at the original spectral poles vanish. Only $\lambda=0$ and $\lambda=\infty$ remain, so their contributions imply
\begin{equation}\label{eq:app-constant-rule}
 [P]_0=[P]_\infty,
\end{equation}
where the brackets denote the constant term in the Laurent expansion at the indicated endpoint. 
In other words, the absence of residues at the spectral poles turns a local property of the auxiliary wave functions into a relation between their behavior at zero and infinity.
We will use this relation twice: the first product gives a  constraint from the spectral-space operator, while the second determines how the zero moves. The separate kernel argument \eqref{eq:app-rho-origin} has already established $\varrho(0)=0$. We can therefore write
\begin{equation}
 \varrho(\lambda)=\frac{c_\infty}{\lambda}
 +O(\lambda^{-2})\quad(\lambda\to\infty),
 \qquad
 \varrho(\lambda)=c_0\lambda+O(\lambda^2)
 \quad(\lambda\to0),
\end{equation}
where
\begin{equation}
 c_\infty=\sum_p v_p,\qquad
 c_0=-\sum_p\frac{v_p}{p^2}.
\end{equation}
These two coefficients describe the endpoint behavior that enters the remaining residue calculations.

For the first application, we choose $P(\lambda)=(\mathcal H_{\rm sp}\psi)(\lambda)\psi(-\lambda)$.
Here the common-focal condition is essential: it guarantees that $\mathcal H_{\rm sp}\psi$ also has the required pole behavior.
After removing the exponential, the operator acts as
\begin{equation}\label{eq:app-gauge-spectral}
 e^{-f}\mathcal H_{\rm sp}(e^f\varrho)
 =-\partial^2\varrho-2(\partial f)\partial\varrho
 +\left[U-\partial^2f-(\partial f)^2\right]\varrho.
\end{equation}
At infinity and at the origin, only the leading terms $(\nu^2-\mathfrak a^2)\lambda^2$ and $(\nu^2-\mathfrak b^2)\lambda^{-2}$, respectively, in the square bracket contribute to the Laurent constants of the product.
The equality \eqref{eq:app-constant-rule} then gives
\begin{equation}\label{res:one}
 (\mathfrak a^2-\nu^2)c_\infty^2
 =(\mathfrak b^2-\nu^2)c_0^2.
\end{equation}
This relation is the global consequence of the pole cancellation produced by common focality.

The second application tells us how the zero moves. We differentiate $\psi$ along the branch $T(\mathfrak a(\mathfrak b),\mathfrak b)=0$, including the dependence of both the null vector $v$ and $\mathfrak a$ on $\mathfrak b$. Because the spectral poles themselves remain fixed, this derivative again has the local form \eqref{res:local}. Writing $\mathfrak a'=\frac{d\mathfrak a}{d\mathfrak b}$, the rational part of $\frac{d\psi}{d\mathfrak b}$ reads then
\begin{equation}
 \frac{d\varrho}{d\mathfrak b}
 +\left(-\mathfrak a'\lambda+\frac1\lambda\right)\varrho.
\end{equation}
Since $\varrho(0)=0$ holds along the whole branch, the derivative $\frac{d\varrho}{d\mathfrak b}$ also vanishes there. The displayed rational function consequently tends to $-\mathfrak a'c_\infty$ at infinity and to $c_0$ at the origin. Applying \eqref{eq:app-constant-rule} to the product of this differentiated wave with its reflected counterpart gives
\begin{equation}\label{res:two}
 (\mathfrak a')^2 c_\infty^2=c_0^2.
\end{equation}

We can now eliminate the coefficients $c_0$ and $c_\infty$. The relations do not depend on the normalization of the null vector: rescaling $v$ along the branch adds to its derivative a multiple of $\psi$, which contributes neither endpoint constant. To justify dividing by $c_\infty$, we examine the large-$\mathfrak b$ limit. 
On a branch with asymptote \eqref{eq:app-root-asymptote}, all components of $v$ outside the doublet $p,-p$, where $p^2=s_i$, vanish in this limit after a suitable normalization. The remaining $2\times2$ block tends to
\begin{equation}
 \frac{1}{2p}\begin{pmatrix}1&-1\\1&-1\end{pmatrix}.
\end{equation}
Its nonzero null vector has equal components, and hence a nonzero sum. Therefore $c_\infty=\sum_p v_p\ne0$ near infinity.
Combining \eqref{res:one} and \eqref{res:two} yields
\begin{equation}\label{eq:res-root-ode}
 (\mathfrak b^2-\nu^2)
 \left(\frac{d\mathfrak a}{d\mathfrak b}\right)^2
 =\mathfrak a^2-\nu^2.
\end{equation}
This differential equation is the central outcome of the residue argument: under common focality, the motion of every zero is governed by the same equation, independently of $N$. The individual spectral nodes enter only through the asymptotic slopes.

\subsection{Reconstructing the quadratic factors}

We now solve \eqref{eq:res-root-ode} near large positive real $\mathfrak b$. Writing $\mathfrak b=\nu\cosh t$ with $t>0$ gives $(d\mathfrak a/dt)^2\!=\!\mathfrak a^2-\nu^2$.
The nonconstant branches selected by \eqref{eq:app-root-asymptote} hence satisfy $d^2\mathfrak a/dt^2\!=\!\mathfrak a$, so
\begin{equation}
 \mathfrak a=C_0 e^t+D_0 e^{-t},\qquad C_0D_0=\frac{\nu^2}{4}.
\end{equation}
For $s_{i}=m_a,m_a^{-1}$, the two possible slopes \eqref{eq:app-root-asymptote} determine the constants as $C_0=-\nu m_a/2$, $D_0=-\nu/(2m_a)$, or with $m_a$ and $m_a^{-1}$ interchanged. Equivalently, the two zero branches are
\begin{equation}\label{eq:app-roots-explicit}
 \mathfrak a_{a,\pm}(\mathfrak b)
 =-\frac12\left[
 u_a\mathfrak b\pm\sqrt{\Delta_a}\sqrt{\mathfrak b^2-\nu^2}
 \right].
\end{equation}
Their sum is $-u_a\mathfrak b$ and their product is $\mathfrak b^2+\nu^2\Delta_a/4$. Hence the two zeros associated with the reciprocal pair $a$ are precisely the roots of
\begin{equation}
 \mathfrak a^2+u_a\mathfrak a\mathfrak b
 +\mathfrak b^2+\frac{\nu^2}{4}\Delta_a
 =\left(\mathfrak a+\frac{\mathfrak b}{m_a}\right)
  \left(\mathfrak a+m_a\mathfrak b\right)
  +\frac{\nu^2}{4}\Delta_a.
\end{equation}
This makes the factorization mechanism transparent: the two reduced nodes in a reciprocal pair become two zero branches of a single quadratic polynomial.

We have accounted for all $2N$ zeros of $T$ when $\mathfrak b$ is sufficiently large. Moreover, $T$ is a polynomial of degree $2N$ in $\mathfrak a$ with leading coefficient 1 by \eqref{eq:app-leading}. It must therefore equal the product of the $N$ quadratics above for those values of $\mathfrak b$. Since both sides are polynomials in $\mathfrak a$ and $\mathfrak b$, equality on this interval implies identity for all values of the variables. This completes the proof of \eqref{eq:app-factorization}.

\subsection{Reflection symmetry and the physical potential}

Before returning to the physical coordinates, we verify the reflection property later used in Appendix~\ref{app:BD}. We define the permutation matrix $\Pi$ that exchanges the two nodes $m_{a}\leftrightarrow m_{a}^{-1}$ of each reciprocal pair, corresponding to $s_{i} \leftrightarrow s_{i}^{-1}$.
This gives $\Pi L\Pi^t=-SLS$ and $\Pi \Theta\Pi^t=-\Theta$.
We also define $\mathsf P=\operatorname{diag}(S^{-1}\Pi,\Pi)$ and $J=\operatorname{diag}(\ii I,-\ii I)$. The diagonal block obeys $S^{-1}\Pi D(\mathfrak b,\mathfrak a)\Pi^t=D(\mathfrak a,\mathfrak b)$, and the full matrix satisfies
\begin{equation}\label{eq:app-reflection-congruences}
 \mathsf P\Omega(\mathfrak b,\mathfrak a)\mathsf P^t
 =J\Omega(\mathfrak a,\mathfrak b)J^t.
\end{equation}
Both congruence matrices have determinant one, so the Pfaffian is symmetric under interchange of its arguments: $T(\mathfrak b,\mathfrak a)=T(\mathfrak a,\mathfrak b)$.
Its terms have even total degree, as follows already from the Pfaffian matchings. In our physical convention, the reflections $x\mapsto-x$ and $y\mapsto-y$ act on $(\mathfrak a,\mathfrak b)$ as $(\mathfrak b,\mathfrak a)$ and $(-\mathfrak b,-\mathfrak a)$, respectively.
The centered Pfaffian, and therefore the potential, is thus even in both $x$ and $y$. This also shows why the reflected convention for $A$ at the start of the proof does not affect the physical result.

Finally, using $\mathfrak a=\ii k\bar z/2$, $\mathfrak b=-\ii kz/2$, and $\nu=k\ell/2$, we find
\begin{equation}
 \left(\mathfrak a+\frac{\mathfrak b}{m_a}\right)
 \left(\mathfrak a+m_a\mathfrak b\right)=k^2R_a(x,y),
 \qquad
 \frac{\nu^2}{4}\Delta_a=\frac{k^2\ell^2}{16}\Delta_a.
\end{equation}
With the highest-degree term normalized to $\prod_a R_a$ as in Section~\ref{sec:allN-integrability}, equation \eqref{eq:app-factorization} becomes
\begin{equation}\label{eq:tauN-appendixA.5}
 \tau_N(x,y)=\prod_{a=1}^N
 \left(R_a(x,y)+\frac{\ell^2}{16}\Delta_a\right).
\end{equation}
Each factor is a quadratic form with the same focal length $\ell$. This is why the apparently complicated $N$-lump Pfaffian yields a single elliptically separable Schr\"odinger potential once the spectral equilibrium condition is imposed.

There is also a useful interpretation of the zeros in complex elliptic coordinates. Using $m_a=e^{q_a}$ and rewriting the terms in \eqref{eq:tauN-appendixA.5} as in \eqref{eq:allN-RCT}, each of the vanishes at
\begin{equation}\label{eq:app-elliptic-zeros}
 \xi=\pm\frac{q_a}{2}+\frac{\ii\pi}{2}\pmod{\ii\pi},
 \qquad\text{or}\qquad
 \eta=\frac{\pi}{2}\pm\frac{\ii q_a}{2}\pmod{\pi}.
\end{equation}
These are exactly the locations of the double poles of the radial and angular P\"oschl--Teller potentials in \eqref{eq:ptpotentials}. The algebraic factorization and the one-dimensional potentials thus provide two complementary descriptions of the same spectral structure underlying the separation of variables. Two Lean~4 formalizations of the all-$N$ Pfaffian
factorization theorem are provided as supplementary material.

\section{Bertrand--Darboux test}
\label{app:BD}

We establish here the converse of Section~\ref{sec:mechanism} for generic regular Grinevich potentials on the positive branch. We first show that the existence of an independent second-order commuting operator requires all constituent centers to coincide, up to translation. For these centered configurations, we then reduce the general Killing tensor using the reflection symmetries of the potential, extract the first two homogeneous degrees of the Pfaffian, and show that the Bertrand--Darboux equation forces the common-focal condition.

\subsection{General Killing tensor and coincident centers}
A general symmetric second-order Killing tensor 
\begin{equation}\label{eq:Killing-tensor}
\partial_{i}K_{jk}+\partial_{j}K_{ik}+\partial_{k}K_{ij}=0 \,\, ,
\qquad \qquad K_{ij}=K_{ji} \,\, ,
\end{equation}
can be written, in the Euclidean plane, as
\begin{equation}\label{eq:app-BD-Killing}
K^{ij}=\begin{pmatrix}
\theta_1-2\theta_4y+\theta_6y^2 &
\theta_3+\theta_4x-\theta_5y-\theta_6xy\\
\theta_3+\theta_4x-\theta_5y-\theta_6xy &
\theta_2+2\theta_5x+\theta_6x^2
\end{pmatrix}.
\end{equation}
Since $H_N$ equals its formal transpose, the symmetric and antisymmetric parts of any commuting operator under formal transposition commute separately with $H_N$. For an operator of order at most two, the antisymmetric part has order at most one. Its vector field must be a Euclidean Killing field preserving $V_N$. The decay of the nonzero potential excludes translation invariance, while the angular dependence of its leading large-distance profile, derived below, excludes rotation invariance about any center.

It therefore suffices to consider $\tilde Q=-D_K+W(x,y)$, with $D_K=\partial_i(K^{ij}\partial_j)$. For a given $K$, the scalar term $W$ exists locally if and only if $\mathrm{d}(K\,\mathrm{d}V_N)=0$, the Bertrand--Darboux compatibility condition. Indeed, since \eqref{eq:Killing-tensor} implies $[\Delta,D_K]=0$ in the Euclidean plane, this condition follows from
\begin{equation}
[H_{N},\tilde{Q}]=-[\Delta,W]-[V_{N},D_{K}]=0
\qquad 
\longleftrightarrow 
\qquad
\partial_{i}W=K_{ij}\partial^{j}V_{N} \,\, ,
\end{equation}
by demanding $\partial_{k}\partial_{i}W=\partial_{i}\partial_{k}W$. This translates into $\partial_{[k}(K_{i]j}\partial^{j}V_{N})=0$, which in Cartesian coordinates reads
\begin{equation}
\begin{aligned}\label{eq:app-BD-general}
0={}&(\theta_1-\theta_2)V_{xy}
 +\theta_3(V_{yy}-V_{xx})  
\\
&+\theta_4\bigl[x(V_{yy}-V_{xx})-2yV_{xy}-3V_x\bigr]
\\
&+\theta_5\bigl[y(V_{xx}-V_{yy})-2xV_{xy}-3V_y\bigr]
\\
&+\theta_6\bigl[xy(V_{xx}-V_{yy})
 +(y^2-x^2)V_{xy}+3yV_x-3xV_y\bigr],
\end{aligned}
\end{equation}
where $V=V_N$ on the right-hand side.

So far we have not used the assumption that the constituent lumps have the same center. We now show that, on the regular positive branch with distinct spectral pairs, this is actually required by the Bertrand--Darboux equation.
We allow each reciprocal pair to have an independent center $z_a^{(0)}=x_a^{(0)}+iy_a^{(0)}$, as in Section~\ref{sec:grinevich}.

The important observation is that relative displacements enter the large-distance potential one order below its leading term. In the Pfaffian, the contribution containing all $2N$ entries of $D$ is the product of the elementary quadratic forms centered at $z_a^{(0)}$.
Every other matching has at most $2N-2$ entries of $D$ and cannot contribute to the two highest polynomial degrees. With the normalization of the leading term used in the main text, we therefore have
\begin{equation}\label{eq:app-BD-shifted-leading}
\begin{aligned}
\tau_N(x,y)
&=\prod_{a=1}^N R_a(x-x_a^{(0)},y-y_a^{(0)})
  +O(|z|^{2N-2}),\\[4pt]
R_a(x,y)
&=A_a x^2+B_a y^2,
\qquad
A_a=\frac{u_a-2}{4},
\quad B_a=\frac{u_a+2}{4}.
\end{aligned}
\end{equation}
In particular, the leading part of the potential is independent of the centers, while their relative positions first enter at the next order.

We first check that no different type of quadratic symmetry can evade this conclusion. The leading term $V_{-2}$ of the potential is homogeneous of degree $-2$ and is separately even in $x$ and $y$.
If $\theta_6=0$, the highest-order contribution to \eqref{eq:app-BD-general} involves $\theta_4$ and $\theta_5$ acting on $V_{-2}$ and scales as $|z|^{-3}$. These two contributions have different reflection parities. Neither vanishes for distinct regular $u_a>2$, as follows from their poles on the distinct complex lines $R_a=0$.
We must therefore have $\theta_4=\theta_5=0$.
The next order then separates the $\theta_3$ and $\theta_1-\theta_2$ terms by parity and similarly gives $\theta_3=0$ and $\theta_1=\theta_2$. This leaves only the metric tensor. Hence any independent quadratic integral requires $\theta_6\ne0$.

When $\theta_6\ne0$, the quadratic part of the Killing tensor determines a preferred center
\begin{equation}\label{eq:app-BD-Killing-center}
 z_0=-\frac{\theta_5}{\theta_6}
       +i\frac{\theta_4}{\theta_6}.
\end{equation}
We translate the origin to $z_0$, which removes the linear terms in the Killing tensor, and continue to denote the translated coordinate by $z$.
The remaining displacements are
$\delta_a=z_a^{(0)}-z_0=\delta_{a,x}+i\delta_{a,y}$.
Expanding \eqref{eq:app-BD-shifted-leading} at large $|z|$, we obtain
\begin{equation}\label{eq:app-BD-shifted-potential}
 \begin{aligned}
 V_N&=V_{-2}+V_{-3}+O(|z|^{-4}),\\
 V_{-2}&=-2\sum_{a=1}^N\Delta\log R_a,\\
 V_{-3}&=2\sum_{a=1}^N
     (\delta_{a,x}\partial_x+\delta_{a,y}\partial_y)
     (\Delta\log R_a),
 \end{aligned}
\end{equation}
where $V_{-j}$ denotes a term homogeneous of degree $-j$.

We now examine the first order in the Bertrand--Darboux equation that is sensitive to the displacements. The coefficient of $\theta_6$ in \eqref{eq:app-BD-general} is the differential operator
\begin{equation}\label{eq:app-BD-angular-operator}
 \begin{aligned}
 \mathcal D_0[V]
 &=xy(V_{xx}-V_{yy})+(y^2-x^2)V_{xy}
       +3yV_x-3xV_y\\
 &=-\left(|z|\partial_{|z|}+2\right)\partial_\vartheta V,
 \qquad x=|z|\cos\vartheta,\quad y=|z|\sin\vartheta.
 \end{aligned}
\end{equation}
It annihilates $V_{-2}$ identically. In the coordinates centered on the Killing tensor, the other, constant-tensor terms first contribute at order $|z|^{-4}$. At order $|z|^{-3}$, the compatibility condition thus reduces to $\mathcal D_0[V_{-3}]=0$. Because $V_{-3}$ has degree $-3$, this is equivalent to $\partial_\vartheta V_{-3}=0$.
But $V_{-3}$ is odd under $z\mapsto-z$, whereas a function depending only on $|z|$ is even.
Therefore $V_{-3}$ must vanish:
\begin{equation}\label{eq:app-BD-shifted-dipole}
 \sum_{a=1}^N
 (\delta_{a,x}\partial_x+\delta_{a,y}\partial_y)
 (\Delta\log R_a)=0.
\end{equation}

Finally, we show why the displacements cannot cancel between different reciprocal pairs. Since $B_a-A_a=1$, the elementary contribution is
\begin{equation}\label{eq:app-BD-shifted-poles}
 \Delta\log R_a
 =\frac{2(A_a x^2-B_a y^2)}{R_a^2}.
\end{equation}
Its directional derivative in \eqref{eq:app-BD-shifted-dipole} has a third-order pole on each of the complex lines $y=\pm i\sqrt{A_a/B_a}\,x$, where $R_a=0$.
For distinct $u_a>2$ these lines are different for every pair, so singularities from different pairs cannot cancel.
On either line the leading pole is proportional to
\[
 (A_a x^2-B_a y^2)
 (A_a\delta_{a,x}x+B_a\delta_{a,y}y).
\]
The first factor is nonzero at a generic point of the line.
Demanding cancellation on both lines therefore gives $\delta_{a,x}=\delta_{a,y}=0$ for each $a$.
We conclude that all centers must coincide,
\begin{equation}\label{eq:app-BD-coincident-centers}
 z_1^{(0)}=\cdots=z_N^{(0)}=z_0.
\end{equation}
An overall translation then brings us to the centered family.
Thus, within this regular positive branch, the centered analysis below does not discard any quadratically integrable configurations.

\subsection{Reduction to the centered elliptic Killing tensor}
As a result of the analysis around equation \eqref{eq:app-reflection-congruences}, the centered potential is separately even in $x$ and $y$. Consequently, the terms multiplying $\theta_3$, $\theta_4$, and $\theta_5$ in \eqref{eq:app-BD-general} have, respectively, even--even, odd--even, and even--odd parity, whereas the remaining terms have odd--odd parity. Contributions cannot cancel across these sectors. Moreover, for generic regular spectral data, none of these three expressions vanishes identically.

This follows directly from the leading homogeneous part
of the centered Pfaffian, which is proportional to
$\prod_a R_a$, with $R_a$ defined in \eqref{eq:allN-R}. Consequently, at large distances,
\begin{equation}\label{eq:app-BD-leadingV}
V_N(x,y)=-2\sum_{a=1}^N\Delta\log R_a+O\left(|z|^{-4}\right),
\qquad |z|^2=x^2+y^2.
\end{equation}
The leading homogeneous contribution has distinct complex poles at $R_a=0$, or equivalently
$(u_a+2)y^2=-(u_a-2)x^2$.
Near each such locus, its second derivatives behave as
\begin{equation}
\partial_i\partial_j(-2\Delta\log R_a)
=
\frac{12|\nabla R_a|^2(R_a)_i(R_a)_j}{R_a^4}
+O\left(R_a^{-3}\right).
\end{equation}
Since $|\nabla R_a|^2=-(u_a-2)x^2\neq0$ on $R_a=0$ at generic points, these fourth-order poles are genuine.
Their coefficients in the three parity sectors give
\begin{equation}\label{eq:app-BD-parity-poles}
\begin{aligned}
 (R_{a,y}^2-R_{a,x}^2)\big|_{R_a=0}
   &=-\frac{u_a(u_a-2)}{2}x^2,\\
 [x(R_{a,y}^2-R_{a,x}^2)-2yR_{a,x}R_{a,y}]\big|_{R_a=0}
   &=-(u_a-2)x^3,\\
 [y(R_{a,x}^2-R_{a,y}^2)-2xR_{a,x}R_{a,y}]\big|_{R_a=0}
   &=-(u_a-2)x^2y.
\end{aligned}
\end{equation}
These are nonzero on a generic point of the complex locus for the regular positive branch $u_a>2$. As the loci for distinct $a$ do not coincide, singular parts from different pairs cannot cancel. Thus \begin{equation}\label{eq:app-BD-parity}
\theta_3=\theta_4=\theta_5=0.
\end{equation}
If $\theta_6=0$, the remaining equation becomes $(\theta_1-\theta_2)V_{xy}=0$, which leaves only the metric tensor because $V_{xy}$ is not identically zero for generic data. For an independent quadratic symmetry we must therefore have $\theta_6\ne0$. Rescaling the tensor to set $\theta_6=1$ and defining the (at first signed) parameter $\sigma=\theta_2-\theta_1$, equation \eqref{eq:app-BD-general} becomes
\begin{equation}\label{eq:app-BD-operator}
 \mathcal D_\sigma[V_N]=0,
 \qquad
 \mathcal D_\sigma[V_N]
 =xy(V_{xx}-V_{yy})+(y^2-x^2-\sigma)V_{xy}
   +3yV_x-3xV_y.
\end{equation}
On the positive branch, $\sigma=\ell^2>0$ in the elliptic coordinates of \eqref{eq:elliptic-coordinates}. Negative $\sigma$ describes the same elliptic symmetry with its focal axis rotated by $\pi/2$, as discussed after the common-focal condition
\eqref{eq:common-focal-condition}.

\subsection{The next-to-leading coefficient of the Pfaffian}
We next determine the spectral coefficients needed in the asymptotic Bertrand--Darboux equation. We recall the reduced nodes $s_i$, the diagonal entries $d_i=\mathfrak a+\mathfrak b/s_i$ of $D$, and the quadratic forms
\begin{equation}\label{eq:app-BD-R}
 R_a(x,y)=\frac{y^2-x^2}{2}+\frac{u_a}{4}(x^2+y^2),
 \qquad d_{2a-1}d_{2a}=k^2R_a.
\end{equation}
We use the signed normalization $\widehat\tau_N=(-1)^N\operatorname{Pf}\Omega=k^{2N}\tau_N$,
whose highest-degree term is $\prod_a(k^2R_a)$.
We write the first two homogeneous degrees as
\begin{equation}\label{eq:app-BD-subleading-expansion}
\widehat\tau_N
=\prod_{a=1}^N(k^2R_a)
 +\sum_{a=1}^N h_a\prod_{b\ne a}(k^2R_b)
 +O\left(|z|^{2N-4}\right).
\end{equation}
Since the centered Pfaffian is separately even in $x$ and $y$, and the $u_a$ are distinct, the polynomials $\prod_{b\ne a}R_b$ form a basis for homogeneous polynomials of degree $N-1$ in $x^2$ and $y^2$. The decomposition above is therefore unique, with coefficients $h_a$ to be determined. Dividing the next-to-leading term by the leading one gives
\begin{equation}
\frac{[\widehat\tau_N]_{2N-2}}{[\widehat\tau_N]_{2N}}
=
\sum_{a=1}^N\frac{h_a}{k^2R_a}
=
\sum_{a=1}^N\frac{h_a}{d_{2a-1}d_{2a}}.
\end{equation}
We now compute the same ratio directly from the Pfaffian expansion. The terms of degree $2N-2$ contain one entry of $L$, one entry of $\Theta$, and the remaining $2N-2$ entries of $D$. Using the expression for the non-diagonal entries $(\Theta)_{ij}=-\frac{s_i+s_j}{s_i-s_j}$ for $i\ne j$, their sum gives
\begin{equation}\label{eq:app-BD-subleading-ratio}
\frac{[\widehat\tau_N]_{2N-2}}{[\widehat\tau_N]_{2N}}
=
\sum_{i<j}
\frac{2(s_i+s_j)}{(s_i-s_j)^2d_i d_j}.
\end{equation}

To determine the coefficients $h_a$, we compare these two representations as rational functions of $t=-\mathfrak b/\mathfrak a$, so that $d_i=\mathfrak a(1-t/s_i)$. Both expressions have only simple poles at $t=s_i$ and vanish as $t\to\infty$. Let $\bar\imath$ denote the reciprocal partner of $i$, for which $s_{\bar\imath}=s_i^{-1}$.
At $t=s_i$, only the term associated with the reciprocal pair containing $s_i$ contributes a pole in the first representation. Equating its coefficient of $1/d_i$ with that of the Pfaffian expression gives
\begin{equation}\label{eq:app-BD-residue}
h_a
=
\left.
d_{\bar\imath}
\sum_{j\ne i}
\frac{2(s_i+s_j)}{(s_i-s_j)^2d_j}
\right|_{t=s_i}
=
2(s_i^2-1)
\sum_{j\ne i}
\frac{s_j(s_i+s_j)}{(s_i-s_j)^3}
=
\frac{\Lambda_i\Delta_a}{4},
\qquad i\in\{2a-1,2a\}.
\end{equation}
Using the reciprocal-pair identity
$\Lambda_{2a-1}=\Lambda_{2a}=8{\cal F}_a$,
we finally obtain
\begin{equation}\label{eq:app-BD-ha}
h_a=2{\cal F}_a\Delta_a.
\end{equation}
Since the coefficients agree at every pole and both rational functions vanish at infinity, the two representations coincide identically. This determines the next-to-leading Pfaffian coefficient for arbitrary $N$.

\subsection{The first restrictive Bertrand--Darboux order}
Next, we rescale $h_a$ as
\begin{equation}\label{eq:app-BD-hhat}
 \widehat h_a=\frac{h_a}{k^2}
 =\frac{2{\cal F}_a\Delta_a}{k^2}.
\end{equation}
Equation~\eqref{eq:app-BD-subleading-expansion} then implies
\begin{equation}\label{eq:app-BD-potential-asymptotic}
 \begin{split}
 \widehat\tau_N
   &=k^{2N}\prod_{a=1}^N(R_a+\widehat h_a)
     +O\left(|z|^{2N-4}\right),\\
 V_N&=\sum_{a=1}^N\bigl[-2\Delta\log(R_a+\widehat h_a)\bigr]
     +O\left(|z|^{-6}\right).
 \end{split}
\end{equation}
The second equality follows because the logarithms of the two
polynomials differ only by $O\left(|z|^{-4}\right)$; taking a Laplacian lowers the asymptotic order by two.

For a single quadratic $R_a$, direct differentiation gives the
identity
\begin{equation}\label{eq:app-BD-single-identity}
\begin{aligned}
\mathcal D_\sigma&[-2\Delta\log(R_a+\widehat h_a)]
\\
& =\frac{384xy\,(\sigma\Delta_a-16\widehat h_a)}{
 \bigl[4\widehat h_a+(u_a-2)x^2+(u_a+2)y^2\bigr]^4} \bigl[2u_a\widehat h_a+(u_a-2)x^2-(u_a+2)y^2\bigr].
 \end{aligned}
\end{equation}
Combining this with \eqref{eq:app-BD-potential-asymptotic}, we introduce polar coordinates $x=|z|\cos\vartheta$, $y=|z|\sin\vartheta$, so that
$R_a=|z|^2(u_a-2\cos2\vartheta)/4$. Retaining the first nonzero homogeneous order then yields
\begin{equation}\label{eq:app-BD-leading-obstruction}
 \mathcal D_\sigma[V_N]
 =\frac{192\sin2\vartheta}{|z|^4}
 \sum_{a=1}^N
 (\sigma\Delta_a-16\widehat h_a)
 \frac{u_a\cos2\vartheta-2}
      {(u_a-2\cos2\vartheta)^4}
 +O\left(|z|^{-6}\right).
\end{equation}
The leading $|z|^{-2}$ order has cancelled automatically, as expected
from the homogeneous top-degree Pfaffian.

For distinct regular reciprocal pairs, the functions in the sum have distinct fourth-order poles at $\cos2\vartheta=u_a/2$. At each such pole the numerator satisfies $u_a\cos2\vartheta-2=\Delta_a/2\ne0$, so no cancellation between different values of $a$ is possible. Hence the condition
$\mathcal D_\sigma[V_N]=0$ requires
\begin{equation}\label{eq:app-BD-necessity-final}
 \sigma\Delta_a-16\widehat h_a=0
 \quad\Longrightarrow\quad
 {\cal F}_a=\frac{k^2\sigma}{32},
 \qquad a=1,\ldots,N.
\end{equation}
On the positive real branch, $\sigma=\ell^2$ and this is exactly the common-focal condition~\eqref{eq:common-focal-condition}. Thus the condition is necessary and sufficient for quadratic integrability in the generic regular centered class, with the rotated negative branch understood as explained above.

Finally, $\sigma$ is uniquely fixed whenever the nontrivial integral exists: two values $\sigma_1\ne\sigma_2$ in \eqref{eq:app-BD-operator} would imply
$(\sigma_1-\sigma_2)V_{xy}=0$, contradicting $V_{xy}\not\equiv0$. Hence, modulo the identity and the Hamiltonian, there is only one independent quadratic symmetry for generic common-focal data
\begin{equation}\label{eq:app-BD-commutant}
 \mathcal C_2(H_N)=\operatorname{span}\{1,H_N,Q_N\}.
\end{equation}
This conclusion does not exclude possible higher-order commuting operators.
Lean~4 formalizations of the converse results concerning
Pfaffian factorization, Bertrand--Darboux compatibility
and the existence of an independent quadratic integral
are provided as supplementary material.

\bibliographystyle{unsrt}
\bibliography{references}
\end{document}